\documentclass[11pt,a4paper]{article}
\usepackage[T1]{fontenc}

\usepackage{amsthm}
\usepackage{newtxtext,newtxmath}
\usepackage{mathtools}
\usepackage[left=26mm,right=26mm,top=25mm,bottom=25mm,headheight=14pt]{geometry}
\usepackage{microtype,graphicx,booktabs,enumitem}
\usepackage{tikz}
\usetikzlibrary{calc}
\usepackage[font=small,labelfont=bf]{caption}
\usepackage{setspace}
\usepackage[authoryear,round]{natbib}
\usepackage{xurl}
\usepackage[hidelinks]{hyperref}
\hypersetup{pdftitle={Denoised IPW: Efficient Covariate Adjustment for Rank-Weighted Average Treatment Effects in Randomized Experiments},pdfauthor={Mingqian Guan}}
\usepackage{fancyhdr}
\newcommand{\E}{\mathbb E}
\newcommand{\Pp}{\mathbb P}
\newcommand{\Var}{\operatorname{Var}}

\newcommand{\ind}{\mathbf 1}
\newcommand{\norm}[1]{\left\lVert#1\right\rVert}
\newcommand{\R}{\mathbb R}
\newcommand{\cT}{\mathcal T}
\newcommand{\op}{o_p}
\newcommand{\Op}{O_p}
\newcommand{\Veff}{V_{\mathrm{eff}}}
\newcommand{\wnorm}[1]{\lVert #1\rVert_{w}}
\newcommand{\proj}{\Pi_H}
\newcommand{\rw}{r_w}
\theoremstyle{plain}
\newtheorem{theorem}{Theorem}[section]
\newtheorem{proposition}[theorem]{Proposition}
\newtheorem{corollary}[theorem]{Corollary}
\newtheorem{lemma}[theorem]{Lemma}
\newtheorem{definition}[theorem]{Definition}
\newtheorem{assumption}[theorem]{Assumption}
\theoremstyle{definition}

\theoremstyle{remark}

\setlist[enumerate]{itemsep=3pt,topsep=5pt}
\allowdisplaybreaks[0]
\title{Denoised IPW: Efficient Covariate Adjustment for Rank-Weighted Average Treatment Effects in Randomized Experiments}
\author{Mingqian Guan\thanks{Email: \texttt{mingqianguan@gmail.com}.}\\[4pt]
\small Institute of Social and Economic Research, The University of Osaka\\
\small Graduate School of Economics, Kobe University}
\date{}
\begin{document}
\maketitle
\begin{abstract}
Rank-weighted average treatment effects (RATEs), such as the Qini coefficient and the area under the targeting operator characteristic curve (AUTOC), evaluate a rule that prioritizes individuals for treatment. Two questions remain open: how precise a RATE estimator can be, and when covariate adjustment improves its precision. We derive the efficiency bound for RATEs. As with the average treatment effect, augmented inverse probability weighting (AIPW) attains this bound when the propensity score is known and its outcome regressions are consistent. In practice, however, with regressions learned from limited data, AIPW can be more precise than unadjusted inverse probability weighting (IPW) under the Qini coefficient but less precise under the AUTOC. For randomized experiments, we propose denoised IPW (DIPW). DIPW subtracts a function of the covariates, which we call a denoiser, from the outcome before IPW, and learns how much of it to subtract by least squares weighted by the squared rank weights, which minimizes the variance of the RATE estimator. Asymptotically, DIPW is at least as precise as IPW and as AIPW, and it attains the bound under a weaker condition than AIPW. In a field experiment on water-conservation letters, DIPW with last summer's water use as its denoiser would need a 34--61\% smaller sample to be as precise as AIPW.

\end{abstract}

\clearpage
\section{Introduction}
\label{sec:introduction}

Treatments are increasingly targeted at the individuals expected to benefit most, in applications from precision medicine \citep{collins2015precision} and data-driven marketing \citep{ascarza2018retention} to evidence-based public policy \citep{kitagawa2018who}. Prioritization rules, which rank individuals for treatment, have long been hand-crafted by domain experts or based on baseline risk. They can now be built with causal machine-learning methods that estimate heterogeneous treatment effects from high-dimensional covariates \citep{wager2018causalforest,kunzel2019metalearners,nie2021quasi}. Whatever its origin, a rule's ranking cannot be checked directly, because individual treatment effects are never observed \citep{holland1986statistics}. Uplift modeling evaluates a rule in a randomized experiment, by comparing treated and control outcomes among the individuals it ranks first \citep{radcliffe2007qini,radclifte2008identifying,gutierrez2017causal}. \citet{yadlowsky2025evaluating} unify such measures as rank-weighted average treatment effects (RATEs), which average individual treatment effects with weights that depend on each individual's rank under the rule. The two most common RATEs are the Qini coefficient and the area under the targeting operator characteristic curve (AUTOC).

Decision makers need a precise RATE estimate to judge whether a rule works. Such precision is scarce in experiments: they are often small and costly to enlarge, and when the rule is built by machine learning, part of the sample is set aside to train it. Yet two questions remain open: how precise a RATE estimator can be, and when covariate adjustment reduces its variance. A RATE can be estimated by inverse probability weighting (IPW) of the outcomes, and augmented IPW (AIPW) adds covariate adjustment through outcome regressions. \citet{yadlowsky2025evaluating} find in a simulation that AIPW gives lower variance than IPW. We show that the existing adjustment does not always help: with the same outcome regressions, AIPW can be more precise than IPW under the Qini coefficient yet less precise under the AUTOC, because the two RATEs weight the ranks differently.

We answer both questions. First, we derive the semiparametric efficiency bound for RATEs, which holds for experimental and observational data alike. Compared with the classical case of the average treatment effect (ATE) \citep{hahn1998role}, the efficient influence function of a RATE contains an additional rank term, because the rank weights depend on the unknown covariate distribution. Second, for randomized experiments, we show exactly how covariate adjustment changes the variance and propose denoised IPW (DIPW), an adjustment with a no-harm guarantee.

A RATE estimator is a rank-weighted average of treatment-effect scores, which serve as proxies for individual treatment effects \citep{yadlowsky2025evaluating}. We show that its variance depends on the score only through the score's noise, weighted by the squared rank weights. We characterize this dependence exactly for scores that subtract a function of the covariates from the outcome before applying IPW. We call this function a \emph{denoiser}: subtracting it changes the noise of the score but not its mean. For any denoiser $B$, the RATE estimator with the resulting score $\Gamma(B)$ has asymptotic variance
\begin{equation}\label{eq:intro_identity}
V\{\Gamma(B)\}=\Veff+\E\left[\frac{w(U)^2\{B(X)-B^*(X)\}^2}{p(X)\{1-p(X)\}}\right].
\end{equation}
Here $\Veff$ is the efficiency bound, $w(U)$ is the rank weight of an individual whom the rule ranks at quantile $U$, $p(X)$ is the propensity, and $B^*(x)=\{1-p(x)\}\mu_1(x)+p(x)\mu_0(x)$, with $\mu_t(x)=\E(Y\mid T=t,X=x)$, is the optimal denoiser. The second term is the squared rank-weighted distance between the denoiser and the optimal denoiser. It is the entire excess variance, and it vanishes when $B=B^*$.

The variance identity~\eqref{eq:intro_identity} shows when covariate adjustment reduces the variance. IPW, the unadjusted estimator, has denoiser $B=0$. An adjustment is therefore more precise than IPW if and only if its denoiser is closer to the optimal denoiser, in the rank-weighted distance, than the zero function is. AIPW need not meet this condition, even with a denoiser that improves precision for the ATE. The distance weights the denoiser's errors by the squared rank weights, and the AUTOC's weights grow without bound toward the top of the ranking, so errors there count most. In an example in Section~\ref{subsec:adjusted}, a denoiser is off by $2B^*$ on the top 5\% of the ranking and is exact elsewhere. Subtracting it removes 80\% of IPW's excess variance for the ATE and 46\% under the Qini coefficient, but doubles the excess variance under the AUTOC.

Given a denoiser, IPW fixes its coefficient at zero and AIPW fixes it at one. DIPW instead learns the coefficient by a least-squares regression of the IPW score weighted by the squared rank weights, which minimizes the rank-weighted distance to the optimal denoiser and hence the variance.

In large samples, the RATE estimator with DIPW scores has two properties. First, it attains the bound whenever the optimal denoiser lies in the span of a constant and the given denoiser, whereas AIPW needs the denoiser itself to be optimal. This requirement is demanding: without assumptions such as sparsity, machine-learning methods offer no guarantee of consistency in high dimensions \citep{chernozhukov2017generic}. Second, even with a poor denoiser, the estimator matches or improves on the more precise of the IPW estimator and the AIPW estimator with the same denoiser. We call this guarantee \emph{no harm}.

Both properties hold when the denoiser, the coefficients, and the ranks are all estimated. Our main theorem, which requires neither consistency of the fitted denoiser for the optimal denoiser nor a rate of convergence, shows that the DIPW estimator is asymptotically normal. Because the propensity is set by design, the IPW weight has mean zero given the covariates, so errors in the fitted denoiser add no bias. For inference, we use the half-sample bootstrap of \citet{yadlowsky2025evaluating} and extend its theory to DIPW scores that are computed only once, on the full sample. A denoiser learned by machine learning is thus trained once instead of in each of the hundreds or thousands of bootstrap replicates, which saves substantial computation.

Moreover, DIPW extends to multiple denoisers, which can further improve precision. If the analyst has several candidate denoisers, it learns the combination of all of them that minimizes the variance. This combination is asymptotically at least as precise as the best candidate alone, so the analyst need not diagnose which one reduces the variance most. In our application, combining two denoisers generally matches or improves on the better one across the experiment sizes we consider, and the gain is larger in smaller experiments.

In a simulation with random forests and 3,000 observations, in which the treatment term accounts for less than 2\% of the outcome variance, DIPW intervals with a regression forest had coverage near the nominal level. They were 19--34\% shorter than AIPW intervals with regression forests, a precision that AIPW would reach only with an evaluation sample 1.5--2.3 times as large.

We apply DIPW to a field experiment in which a water utility mailed conservation letters \citep{ferraroPrice2013}, to evaluate the rule that mails last summer's heaviest users first. A common and simple adjustment subtracts pretreatment water use, such as last summer's use, from the outcome \citep{yangTsiatis2001}, as an earlier RATE analysis of this experiment did \citep{jerzakVashisthaDaoud2024}. Water use regresses to the mean, however: households that used the most water last summer tend to use less this summer, even without a letter, so last summer's use is an informative but rough predictor of this summer's use. AIPW subtracts last summer's use with its coefficient fixed at one and so gains only part of the precision this predictor offers. By contrast, DIPW with the same denoiser is more precise: its AUTOC interval excluded zero, whereas those of IPW and AIPW contained it. To be as precise as AIPW, DIPW would need 34--39\% fewer households for the Qini coefficient and 49--61\% fewer for the AUTOC.

\subsection{Related literature}\label{subsec:related_literature}

\citet{yadlowsky2025evaluating} establish central limit theorems for RATE estimators through $L$-statistics. They note that the precision of these estimators depends greatly on the score and recommend AIPW scores. Building on their framework, we characterize exactly how the score affects the variance, derive the semiparametric efficiency bound for RATEs, and propose DIPW, a covariate adjustment for randomized experiments that targets this bound. For a weighted average treatment effect with known weights, the efficiency bound is that of \citet{hirano2003efficient}; rank weights add a rank term. A term of the same form appears in the efficient influence function of the value of the optimal rule under a constraint on the proportion treated \citep{luedtke2016resource}, which links RATEs to resource-constrained treatment rules.

Related measures include the area under the prescriptive effect curve of \citet{imai2023experimental}, which averages the gain over budgets, and the measures used to validate models of heterogeneous treatment effects \citep{chernozhukov2024applied}. Denoising the IPW score has also been used to estimate such models: \citet{guan2025denoised} prove that it lowers the prediction error of a Lasso estimate of the conditional average treatment effect, particularly when treatment effects are small relative to the variability of outcomes. We denoise the IPW score for a different task, the evaluation of a given rule: DIPW learns the coefficients of a denoiser to minimize the variance of the RATE estimator.

In uplift modeling, \citet{bokelmann2024improving} reduce the variance of Qini curves with an AIPW-type adjustment. They subtract a constant or outcome predictions fitted on separate data from the outcome. Holding the ranks fixed, they compute the pointwise variance of the curve and give conditions under which the adjustment lowers it. Their confidence intervals assume asymptotic normality. Our analysis accounts for the estimated ranks: the variance identity gives the exact excess variance of every denoiser, and the efficiency bound gives the smallest attainable variance. DIPW learns the variance-minimizing coefficients for the chosen RATE with a no-harm guarantee, and its intervals rest on a central limit theorem.

For the ATE, \citet{freedman2008regression} shows that regression adjustment can reduce precision. \citet{tsiatis2008covariate} and \citet{lin2013agnostic} show that adjustment with suitably estimated coefficients is asymptotically at least as precise as the unadjusted estimator, whether or not the regression model is correct. \citet{guo2021machine} and \citet{cohen2024noharm} secure the same guarantee by using machine-learning predictions as regressors in a least-squares adjustment. With a known propensity, adjustment with consistently estimated outcome regressions attains the efficiency bound of \citet{hahn1998role} without rate conditions \citep{wager2016highdim}.

DIPW with multiple denoisers extends classical regression adjustment to RATEs. The variance of a RATE estimator is rank-weighted, so the DIPW regression uses the squared rank weights and its coefficients differ from one RATE to another. For the ATE under Bernoulli assignment with a constant propensity, DIPW with the covariates themselves as denoisers is asymptotically equivalent to the interacted regression adjustment of \citet{lin2013agnostic} (Appendix~\ref{app:proofs_dipw}). The DIPW regression follows the principle of empirical efficiency maximization \citep{rubin2008empirical,cao2009improving} and of regression-based control variates \citep{deng2013cuped}. Unlike stacking and super learning \citep{vanderlaan2007super}, it weights denoisers to minimize the variance of the target estimator rather than prediction error.

\subsection{Organization of the paper}\label{subsec:organization}

Section~\ref{sec:rate} states the assumptions and defines the RATE and the treatment-effect scores. Section~\ref{sec:dipw} derives the efficiency bound and the variance identity and constructs DIPW scores for one denoiser. Section~\ref{sec:theory} gives the asymptotic theory of the resulting RATE estimator and half-sample inference, and Section~\ref{sec:several} extends DIPW to multiple denoisers. Section~\ref{sec:simu} reports a simulation, Section~\ref{sec:application} applies DIPW to a field experiment with water-conservation letters, and Section~\ref{sec:conclusion} concludes. The appendices contain the proofs.

\section{Setting and Target}\label{sec:rate}

This section states the assumptions, defines the RATE as the target, and introduces the treatment-effect scores from which a RATE is estimated.

\subsection{Assumptions and the prioritization rule}\label{subsec:setup}

Let $O_i=(Y_i,T_i,X_i)$, $i=1,\ldots,n$, be independent and identically distributed observations of an outcome $Y_i$, a treatment indicator $T_i\in\{0,1\}$, and a vector $X_i\in\mathcal X$ of pretreatment covariates. Under consistency and no interference, $Y_i=T_iY_i(1)+(1-T_i)Y_i(0)$, where $Y_i(1)$ and $Y_i(0)$ are the potential outcomes. The arm-specific outcome regressions and the conditional average treatment effect are
\[
\mu_t(x)=\E(Y_i\mid T_i=t,X_i=x),\qquad
\tau(x)=\E\{Y_i(1)-Y_i(0)\mid X_i=x\}.
\]

\begin{assumption}[Unconfoundedness]\label{assum:unconf}
Treatment is independent of the potential outcomes conditional on covariates:
$T_i\perp\!\!\!\perp (Y_i(1),Y_i(0))\mid X_i$.
\end{assumption}

\begin{assumption}[Overlap]\label{assum:overlap}
There is a constant $\xi>0$ such that the propensity $p(x)=\Pr(T_i=1\mid X_i=x)$ satisfies $\xi<p(x)<1-\xi$ for every $x$ in the support of $X_i$.
\end{assumption}

The propensity may depend on the covariates. We write $p$ for $p(X)$ when the argument is clear. Under Assumptions~\ref{assum:unconf} and~\ref{assum:overlap}, $\tau=\mu_1-\mu_0$.

\begin{assumption}[Known propensity]\label{assum:known}
The propensity $p$ is known.
\end{assumption}

Assumption~\ref{assum:known} holds in randomized experiments, where the propensity is set by design. The efficiency bound of Theorem~\ref{thm:efficiency}(i) does not need this assumption, whereas the variance identity, DIPW, and the asymptotic theory of DIPW do.

Let $S:\mathcal X\to\R$ be the prioritization rule to be evaluated, with larger values indicating higher priority for treatment. The rule can be hand-crafted or learned on a separate training sample. Let $F_S$ be the distribution function of $S(X_i)$, which we assume continuous,\footnote{Rules with ties can be handled by breaking ties at random; see, e.g., \citet{yadlowsky2025evaluating} and \citet[Chapter~15]{chernozhukov2024applied}.} and define the priority quantile
\[
U_i=1-F_S\{S(X_i)\}.
\]
Then $U_i\sim\mathrm{Unif}(0,1)$, and smaller $U_i$ means higher priority. Let $i(j)$ be the observation with the $j$th largest value of $S(X_i)$.

\subsection{TOC, RATE, and treatment-effect scores}

The target compares the treatment effects of those whom the rule ranks first with the average effect. For $u\in(0,1]$, the targeting operator characteristic (TOC) is
\begin{equation}\label{eq:toc}
\operatorname{TOC}(u;S)
=\E\{Y(1)-Y(0)\mid U\le u\}-\E\{Y(1)-Y(0)\}.
\end{equation}
Treating the top fraction $u$ under $S$ rather than a random fraction $u$ changes the population mean outcome by $u\operatorname{TOC}(u;S)$.

A rank-weighted average treatment effect (RATE) integrates this curve against a weighting function $\nu$ \citep{yadlowsky2025evaluating}. Whenever the following integrals are well defined,
\[
\int_0^1\nu(u)\operatorname{TOC}(u;S)\,du
=\E[w(U)\{Y(1)-Y(0)\}],\quad
w(v)=\int_v^1\frac{\nu(u)}{u}\,du-\int_0^1\nu(u)\,du.
\]
The induced rank weight is centered, $\int_0^1w(v)\,dv=0$, so a rule that ranks at random has a RATE of zero. We write the target as
\begin{equation}\label{eq:rate_target}
\theta_w(S)=\E[w(U_i)\{Y_i(1)-Y_i(0)\}].
\end{equation}
The two most common examples are the Qini coefficient (QINI) and the AUTOC,
\begin{align}
\operatorname{QINI}(S)&=\int_0^1u\operatorname{TOC}(u;S)\,du,
&w(u)&=\tfrac12-u,\label{eq:qini_weight}\\
\operatorname{AUTOC}(S)&=\int_0^1\operatorname{TOC}(u;S)\,du,
&w(u)&=-\log u-1.\label{eq:autoc_weight}
\end{align}
QINI weights the TOC by $u$, and its rank weight falls linearly from the top of the ranking to the bottom. AUTOC weights the TOC equally at every $u$. The individuals ranked first enter the TOC at every $u$ and dominate it at small $u$, so their rank weights grow without bound toward the top of the ranking. In the main text, $w$ denotes the QINI or the AUTOC weight, and Appendix~\ref{app:oracle} extends the main results to a general class of rank weights.

The sample analog of \eqref{eq:rate_target} is infeasible, because individual treatment effects are unobserved. A RATE can be estimated from a treatment-effect score $\Gamma_i$, a proxy for the individual treatment effect that recovers the conditional average treatment effect:
\begin{equation}\label{eq:score_condition}
\E(\Gamma_i\mid X_i)=\tau(X_i).
\end{equation}
Every score with $\E|w(U_i)\Gamma_i|<\infty$ identifies the same RATE: by iterated expectations, $\theta_w(S)=\E\{w(U_i)\Gamma_i\}$.

For estimated scores $\widehat\Gamma_i$, the RATE estimator is
\begin{equation}\label{eq:rate_estimator}
\widehat\theta_w
=\frac1n\sum_{j=1}^nw_n(j/n)\widehat\Gamma_{i(j)}.
\end{equation}
The sample rank weights are those of \citet{yadlowsky2025evaluating}, obtained by averaging the sample TOC over the fractions $k/n$ with weight $k/n$ for QINI and equal weights for AUTOC:
\begin{equation}\label{eq:grid_weights}
w_n^{\mathrm{QINI}}(j/n)=\frac{n+1}{2n}-\frac jn,
\qquad
w_n^{\mathrm{AUTOC}}(j/n)=\sum_{l=j}^{n}\frac1l-1.
\end{equation}
The scores constructed in Section~\ref{sec:dipw} plug directly into their estimator. Write $w_{n,i}$ for the sample rank weight attached to observation $i$, so that $w_{n,i(j)}=w_n(j/n)$, and suppress $S$ in $\theta_w(S)$ when convenient.

\section{The Efficiency Bound and Denoised IPW}\label{sec:dipw}

This section answers the two questions of the introduction, how precise a RATE estimator can be and when covariate adjustment reduces its variance, and then constructs DIPW scores.

\subsection{The RATE variance and the score}
\label{subsec:asymptotics}

To compare the precision of different scores, we derive the influence function of the estimator for a given score. It includes a term for the estimated ranks, which depends on the effect profile
\[
\bar\tau(u)=\E\{\tau(X_i)\mid U_i=u\},
\]
the average effect at priority quantile $u$. We impose one condition on it.

\begin{assumption}[Effect profile]\label{ass:profile}
The effect profile can be written as $\bar\tau=\bar\tau_+-\bar\tau_-$, where $\bar\tau_+$ and $\bar\tau_-$ are nondecreasing on $(0,1)$ and $|\bar\tau_\pm(u)|\le M\{u(1-u)\}^{-\delta}$ for constants $M<\infty$ and $0\le\delta<1/2$.
\end{assumption}

Assumption~\ref{ass:profile} holds with $\delta=0$ whenever $\bar\tau$ is of bounded variation. The assumption also allows $\bar\tau$ to diverge slowly at the ends of the ranking, which happens, for example, when the conditional average treatment effect is normally distributed and the rule ranks by this effect.

Define the rank term
\begin{equation}\label{eq:rank_term}
\rho_w(u)=\int_0^1 w'(v)\,\bar\tau(v)\,\{\ind(u\le v)-v\}\,dv .
\end{equation}
The rank term is the influence of observation $i$ through the ranks: adding the observation to the sample shifts the empirical ranks of all others, and with them their rank weights.

\begin{lemma}[Linearization with empirical ranks]\label{lem:oracle_rate}
Suppose Assumption~\ref{ass:profile} holds, and let $\Gamma_i$ satisfy \eqref{eq:score_condition} with $\E(\Gamma_i^4)<\infty$. Then the estimator \eqref{eq:rate_estimator} with scores $\Gamma_i$, written $\widehat\theta_w^{\Gamma}$, satisfies
\begin{equation}\label{eq:oracle_rate_alr}
\sqrt n(\widehat\theta_w^{\Gamma}-\theta_w)
=\frac1{\sqrt n}\sum_{i=1}^n\psi_i(\Gamma)+o_p(1),
\qquad
\psi_i(\Gamma)=w(U_i)\Gamma_i-\theta_w+\rho_w(U_i),
\end{equation}
where $\E\{\psi_i(\Gamma)\}=0$ and $\Var\{\psi_i(\Gamma)\}<\infty$. Consequently $\sqrt n(\widehat\theta_w^{\Gamma}-\theta_w)\rightsquigarrow N[0,\Var\{\psi_i(\Gamma)\}]$.
\end{lemma}

The influence function has two parts. The first, $w(U_i)\Gamma_i-\theta_w$, is the influence function that the estimator would have if the population ranks $U_i$ were known. The second, $\rho_w(U_i)$, corrects for estimating them; it depends on the rule, the effect profile, and the rank weight, but not on the score. Setting $w\equiv1$ gives the average treatment effect: $\rho_w$ vanishes, and $\psi_i(\Gamma)$ reduces to $\Gamma_i-\theta_w$. Appendix~\ref{app:oracle} proves the lemma by the linearization approach of \citet{yadlowsky2025evaluating}, using the $L$-statistic theory of \citet{ShorackWe09}.

Because the rank term does not depend on the score, comparing any score with the infeasible score $\tau(X_i)$ gives
\begin{equation}\label{eq:psi_residual}
\psi_i(\Gamma)=\psi_i(\tau)+w(U_i)\{\Gamma_i-\tau(X_i)\}.
\end{equation}
For a score with $\E\{w(U_i)^2\Gamma_i^2\}<\infty$, write
\[
V(\Gamma)=\Var\{\psi_i(\Gamma)\}.
\]
Under the conditions of Lemma~\ref{lem:oracle_rate}, $V(\Gamma)$ is the asymptotic variance of the estimator with score $\Gamma$.

\begin{proposition}[RATE variance and the score]\label{prop:variance_decomp}
Suppose Assumption~\ref{ass:profile} holds, and let $\Gamma_i$ satisfy \eqref{eq:score_condition} with $\E\{w(U_i)^2\Gamma_i^2\}<\infty$. Then
\begin{equation}\label{eq:variance_decomp}
V(\Gamma)=C_w+\E\left[w(U_i)^2\Var(\Gamma_i\mid X_i)\right],
\qquad C_w=V(\tau),
\end{equation}
and $C_w$ does not depend on the score. If $\E(\Gamma_i^4)<\infty$, then $C_w$ is the asymptotic variance of the infeasible estimator that uses the conditional average treatment effects $\tau(X_i)$ as scores.
\end{proposition}

Proposition~\ref{prop:variance_decomp} splits the variance into a part that the score cannot change and a part that it can. The first, $C_w$, involves the outcomes only through $\tau$: it reflects the variation of effects across individuals and the estimation of the ranks. The second is the noise of the score, weighted by $w(U_i)^2$, so under AUTOC the noise at the top of the ranking counts most. Because $C_w$ scales with the square of the effects and the noise does not, the noise dominates when effects are small relative to the variability of outcomes. A more precise RATE estimator therefore needs a score with less weighted noise.

\subsection{The efficiency bound and the optimal denoiser}\label{subsec:adjusted}

We now apply Proposition~\ref{prop:variance_decomp} to the IPW score and its adjustments. Define the IPW weight and the IPW score by
\begin{equation}\label{IPWscore}
W_i=\frac{T_i-p(X_i)}{p(X_i)\{1-p(X_i)\}},
\qquad Y_i^\dagger=W_iY_i.
\end{equation}
Under Assumptions~\ref{assum:unconf}--\ref{assum:overlap}, the IPW score satisfies \eqref{eq:score_condition} but is noisy, because the IPW weight multiplies the entire outcome. Since $\E(W_i\mid X_i)=0$, subtracting a function $B$ of the covariates from the outcome leaves the conditional mean of the score unchanged: for every measurable $B:\mathcal X\to\R$, the adjusted IPW score
\begin{equation}\label{eq:adjusted_score}
\Gamma_i(B)=W_i\{Y_i-B(X_i)\}
\end{equation}
also satisfies \eqref{eq:score_condition}. We call $B$ a \emph{denoiser}: it changes only the noise term of Proposition~\ref{prop:variance_decomp}.

Denoising covers every score that is affine in $Y_i$ and satisfies \eqref{eq:score_condition} for every distribution of the potential outcomes (Lemma~\ref{lem:class}), so choosing such a score means choosing a denoiser. The IPW score is the case $B=0$, and the AIPW score is the case $B=B_m$, where
\begin{equation}\label{eq:working_aipw}
B_m(x)=\{1-p(x)\}m_1(x)+p(x)m_0(x)
\end{equation}
for outcome regressions $m_1$ and $m_0$. Every denoiser $B$ has this form, with $m_1=m_0=B$, so we call $\Gamma(B)$ the AIPW score with denoiser $B$. We also write IPW and AIPW for the RATE estimators \eqref{eq:rate_estimator} with these scores.

With $m_1=\mu_1$ and $m_0=\mu_0$, AIPW is optimal: Theorem~\ref{thm:efficiency} below shows that $V\{\Gamma(B)\}$ is smallest at the optimal denoiser
\begin{equation}\label{eq:Bstar}
B^*(x)=\{1-p(x)\}\mu_1(x)+p(x)\mu_0(x).
\end{equation}
The optimal denoiser is the $W^2$-weighted regression of $Y$ on $X$, $B^*(x)=\E(W_i^2Y_i\mid X_i=x)/\E(W_i^2\mid X_i=x)$. To measure distances between denoisers, define the variance weight and the rank-weighted norm
\begin{equation}\label{eq:rw_norm}
\rw(X)=\frac{w(U)^2}{p(X)\{1-p(X)\}},\qquad
\wnorm{f}^2=\E\{\rw(X)f(X)^2\}.
\end{equation}

The next theorem derives the efficiency bound without restricting the outcome model or the covariate distribution. The bound is therefore the benchmark for every regular estimator that does not rely on such restrictions, including adjustment by machine learning.

\begin{theorem}[Efficiency bound and variance identity]\label{thm:efficiency}
Suppose Assumptions~\ref{assum:unconf}, \ref{assum:overlap}, and~\ref{ass:profile} hold, and $\E(Y_i^4)<\infty$.
\begin{enumerate}[label=(\roman*)]
\item $\theta_w(S)$ is pathwise differentiable, and $\psi_i\{\Gamma(B^*)\}$ is its efficient influence function, whether or not the propensity is known. Write $\Veff=V\{\Gamma(B^*)\}$.
\item If Assumption~\ref{assum:known} also holds, then for every denoiser $B$ with $\wnorm{B}<\infty$,
\begin{equation}\label{eq:orthogonal_decomp}
\psi_i\{\Gamma(B)\}=\psi_i\{\Gamma(B^*)\}+w(U_i)W_i\{B^*(X_i)-B(X_i)\},
\end{equation}
where the second term is orthogonal to the tangent space of the model with known propensity, and
\begin{equation}\label{eq:distance_identity}
V\{\Gamma(B)\}=\Veff+\wnorm{B-B^*}^2 .
\end{equation}
\end{enumerate}
In particular, $B^*$ minimizes $V\{\Gamma(B)\}$.
\end{theorem}

Part (i) answers the first question. It gives the efficiency bound for RATEs, and by Lemma~\ref{lem:oracle_rate} the RATE estimator with the score $\Gamma(B^*)$ attains it \citep[Lemma~25.23]{vandervaart1998}. By Proposition~\ref{prop:variance_decomp}, the bound is
\[
\Veff=C_w+\E\left[w(U)^2\left\{\frac{\sigma_1^2(X)}{p(X)}+\frac{\sigma_0^2(X)}{1-p(X)}\right\}\right],
\qquad \sigma_t^2(x)=\Var(Y\mid T=t,X=x).
\]
Because ranks depend on the unknown covariate distribution, the efficient influence function contains a rank term, which enters the bound through $C_w$.

Part (ii) answers the second question and gives a geometric principle for constructing scores: the excess variance of an adjusted score is the squared rank-weighted distance of its denoiser from $B^*$. The optimal denoiser $B^*$ is the same for every rule and every RATE, but the distance is not: it weights each individual by the squared rank weight, so errors of the denoiser matter most at both ends of the ranking under QINI and at the top under AUTOC. Covariate adjustment does not always help. By part~(ii), the adjusted estimator is less precise than IPW whenever $\wnorm{B-B^*}>\wnorm{B^*}$, that is, whenever the denoiser is farther from $B^*$ than zero is.

\begin{proposition}[When AIPW is at least as precise as IPW]\label{prop:aipw_ipw}
Under the conditions of Theorem~\ref{thm:efficiency} and Assumption~\ref{assum:known}, let $B$ be a denoiser with $\wnorm{B}<\infty$. AIPW with denoiser $B$ is at least as precise as IPW, $V\{\Gamma(B)\}\le V(Y^\dagger)$, if and only if $\wnorm{B-B^*}\le\wnorm{B^*}$.
\end{proposition}

With estimated $m_1$ and $m_0$, AIPW improves on IPW only when the error of its denoiser, $B_m-B^*$, is smaller than $B^*$ in the rank-weighted norm. Whether it is small enough also depends on the RATE: the same error counts more under a RATE that puts a larger share of its squared rank weights on the affected individuals. For example, the top 5\% of the ranking carries half of $\E\{w(U)^2\}$ under AUTOC, against 13.6\% under QINI and 5\% for the ATE. Suppose the propensity and $B^*$ are constant, and the denoiser is off by $2B^*$ on the top 5\% and is exact elsewhere. Subtracting it removes 80\% of the excess variance of IPW for the ATE and 46\% under QINI, but doubles it under AUTOC.

\subsection{DIPW scores}\label{subsec:projection}

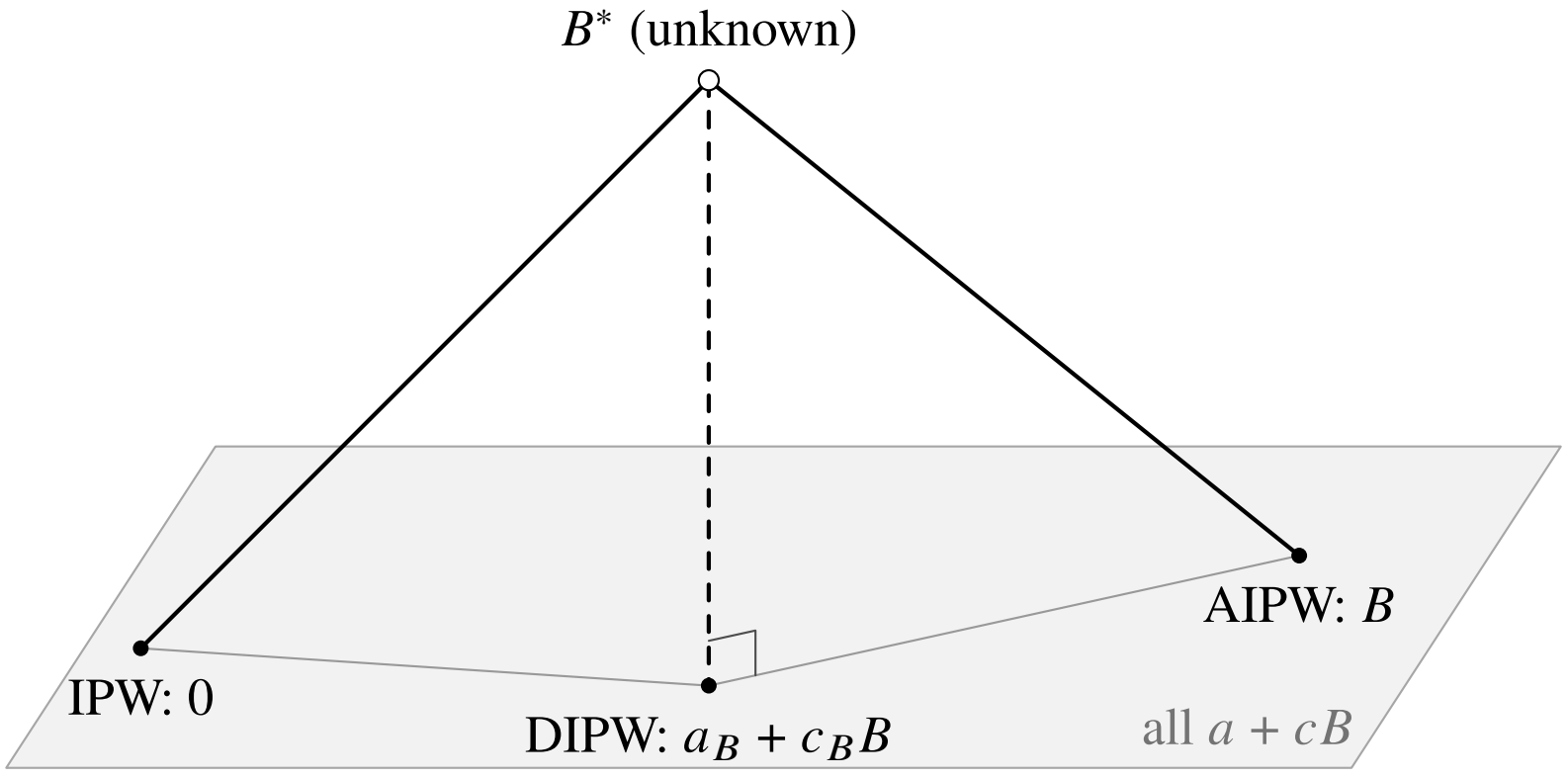
\begin{figure}[!htbp]
\centering
\begin{tikzpicture}[x=1cm,y=1cm,line cap=round,line join=round]
  \fill[black!5] (-0.4,-0.7) -- (8.6,-0.7) -- (10.0,1.45) -- (1.0,1.45) -- cycle;
  \draw[black!35] (-0.4,-0.7) -- (8.6,-0.7) -- (10.0,1.45) -- (1.0,1.45) -- cycle;
  \node[black!55,anchor=south east,font=\small] at (8.75,-0.68) {all $a+cB$};
  \coordinate (O) at (0.5,0.1);
  \coordinate (B) at (8.25,0.72);
  \coordinate (P) at (4.3,-0.15);
  \coordinate (S) at (4.3,3.9);
  \draw[black!40] (O) -- (P) -- (B);
  \draw[thick] (S) -- (O);
  \draw[thick] (S) -- (B);
  \draw[thick,dashed] (S) -- (P);
  \draw[black!70] ($(P)+(0,0.3)$) -- ($(P)+(0.3125,0.3688)$) -- ($(P)+(0.3125,0.0688)$);
  \foreach \pt in {O,B,P} \fill (\pt) circle (1.5pt);
  \fill[white] (S) circle (1.9pt); \draw (S) circle (1.9pt);
  \node[below=2pt,font=\small] at (O) {IPW: $0$};
  \node[below=2pt,font=\small] at (B) {AIPW: $B$};
  \node[below=2pt,font=\small] at (P) {DIPW: $a_B+c_BB$};
  \node[above=1pt,font=\small] at (S) {$B^*$ (unknown)};
\end{tikzpicture}
\caption{DIPW learns $a$ and $c$ so that $a+cB$ is as close as possible to $B^*$. The plane holds the denoisers $a+cB$, including IPW ($0$) and AIPW ($B$). With each of them, the variance exceeds the efficiency bound by its squared distance from $B^*$ in $\wnorm{\cdot}$ (Theorem~\ref{thm:efficiency}). $B^*$ is unknown; the regression \eqref{eq:feasibility} finds the closest point, $a_B+c_BB=\proj B^*$, from the data.}
\label{fig:geometry}
\end{figure}

An analyst rarely knows the optimal denoiser $B^*$ but can easily obtain a denoiser $B$ that tracks it, such as an estimated outcome regression. Shifting and scaling $B$ gives the denoisers $a+cB$, $a,c\in\R$. IPW uses $a=c=0$, and AIPW uses $a=0$ and $c=1$. Both fix $a$ and $c$ in advance. We instead learn them so that $a+cB$ is as close as possible to $B^*$ in $\wnorm{\cdot}$, which by Theorem~\ref{thm:efficiency} gives the smallest variance among these denoisers (Figure~\ref{fig:geometry}).

These coefficients can be found without knowing $B^*$. As Appendix~\ref{app:proofs_dipw} shows, for all $a,c\in\R$,
\begin{equation}\label{eq:feasibility}
\E\big[w(U)^2W^2\{Y-a-cB(X)\}^2\big]
=\E\big[w(U)^2W^2\{Y-B^*(X)\}^2\big]+\wnorm{a+cB-B^*}^2 .
\end{equation}
The left side is the objective of the $w^2$-weighted least-squares regression of the IPW score $Y^\dagger$ on $W$ and $WB$, and the first term on the right does not depend on $(a,c)$. This regression therefore finds the affine function of $B$ closest to $B^*$; we call it the DIPW regression. \citet{guan2025denoised} use its unweighted version to denoise IPW scores for estimating conditional average treatment effects; for RATEs, the squared rank weights make the coefficients specific to the chosen RATE.

\begin{definition}[DIPW score]\label{def:oracle_dipw}
Under the conditions of Theorem~\ref{thm:efficiency} and Assumption~\ref{assum:known}, let $B$ be a denoiser with $\wnorm{B}<\infty$ that is not almost surely constant. Let $(a_B,c_B)$ minimize the left side of \eqref{eq:feasibility}, and let $\proj B^*$, with $H=(1,B)'$, be the affine function of $B$ closest to $B^*$ in $\wnorm{\cdot}$. The DIPW score is
\begin{equation}\label{eq:oracle_dipw}
\Gamma_{\mathrm{DIPW},i}=W_i\{Y_i-a_B-c_BB(X_i)\}=\Gamma_i(\proj B^*),
\end{equation}
and the DIPW RATE estimator, or simply DIPW, is the estimator \eqref{eq:rate_estimator} with DIPW scores.
\end{definition}

By \eqref{eq:feasibility}, the two expressions in \eqref{eq:oracle_dipw} agree, and the minimizer is unique (Appendix~\ref{app:proofs_dipw}).

\begin{proposition}[DIPW is the best affine adjustment]\label{prop:oracle_projection}
Under the conditions of Theorem~\ref{thm:efficiency} and Definition~\ref{def:oracle_dipw}, the following hold.
\begin{enumerate}[label=(\roman*)]
\item $V(\Gamma_{\mathrm{DIPW}})=\Veff+\wnorm{B^*-\proj B^*}^2$, and $V(\Gamma_{\mathrm{DIPW}})=\Veff$ if and only if $B^*=a+cB$ almost surely for some $a,c\in\R$. In that case, $\psi_i(\Gamma_{\mathrm{DIPW}})=\psi_i\{\Gamma(B^*)\}$ almost surely, which is the efficient influence function of Theorem~\ref{thm:efficiency}(i).
\item For all $a,c\in\R$,
\begin{equation}\label{eq:projection_reduction}
V\{\Gamma(a+cB)\}-V(\Gamma_{\mathrm{DIPW}})=\wnorm{a+cB-\proj B^*}^2\ \ge0 .
\end{equation}
In particular, DIPW is at least as precise as IPW ($a=c=0$) and as AIPW with denoiser $B$ ($a=0$, $c=1$).
\item The DIPW score is unchanged when $B$ is replaced by $a+cB$ with $c\ne0$.
\end{enumerate}
\end{proposition}

Proposition~\ref{prop:oracle_projection} gives DIPW two properties, both visible in Figure~\ref{fig:geometry}. The first is efficiency. DIPW attains the bound exactly when $B^*$ lies in the plane (part (i)), whereas AIPW attains it only if $B=B^*$. The second is no harm. IPW and AIPW are points of the plane, and DIPW is the point of the plane closest to $B^*$, so DIPW is at least as precise as both for every denoiser (part (ii)). Shifting or rescaling $B$ leaves the plane unchanged, so DIPW is unaffected by errors in the level or scale of the denoiser (part (iii)).

\subsection{The feasible DIPW estimator}\label{subsec:dipwscoreestimation}

We now give an algorithm that estimates a RATE with DIPW scores. DIPW does not need the denoiser to be exactly $B^*$, which gives the analyst freedom in choosing it. A practical choice is the pooled outcome regression $\widehat\mu$, which regresses $Y$ on $X$ in both arms together and so uses every observation. Its limit $\mu(x)=\E(Y_i\mid X_i=x)$ satisfies
\begin{equation}\label{eq:pooled_discrepancy}
\mu(x)-B^*(x)=\{2p(x)-1\}\tau(x).
\end{equation}
Under balanced assignment, $\mu=B^*$, so the pooled regression targets the optimal denoiser. Under imbalanced assignment, it avoids fitting a regression to the smaller arm, which in A/B tests and marketing experiments often contains few individuals. The analyst can also fit regressions separately to the two arms and combine them as $B_m=(1-p)\widehat m_1+p\widehat m_0$, which converges to $B^*$ when both are consistent. This can pay off when $\mu_1$ and $\mu_0$ differ substantially in shape. Section~\ref{sec:several} extends the algorithm to several denoisers.

The implementation cross-fits the denoiser \citep{chernozhukov2018dml}. Fix $K\ge2$ and randomly split the evaluation sample into $K$ folds $I_1,\ldots,I_K$ of about equal size.

\begin{enumerate}[label=\textit{Step \arabic*:},leftmargin=18mm]
\item Choose the denoiser and its training procedure, for instance a pooled regression or the weighted average $B_m$ of arm-specific regressions.
\item For each $k$, fit the denoiser using only $\mathcal T_k=\{O_i:i\notin I_k\}$. Denote the fitted denoiser by $\widehat B_{-k}$ and set $\widehat H_{-k}=(1,\widehat B_{-k})'$.
\item For $i\in I_k$, set $\widehat H_i=\widehat H_{-k}(X_i)$. Rank the full evaluation sample by $S(X_i)$, breaking ties at random, and attach the sample rank weight $w_{n,i}$ of the chosen RATE.
\item Compute the coefficients
\begin{equation}\label{eq:feasible_projection}
\widehat\gamma\in\operatorname*{arg\,min}_{\gamma\in\R^{2}}
\frac1n\sum_{i=1}^n
w_{n,i}^2\{Y_i^\dagger-\gamma'W_i\widehat H_i\}^2 .
\end{equation}
\item Form $\widehat\Gamma_{\mathrm{DIPW},i}=W_i(Y_i-\widehat\gamma'\widehat H_i)$ and compute
\begin{equation}\label{eq:dipw_rate_estimator}
\widehat\theta_{\mathrm{DIPW}}
=\frac1n\sum_{j=1}^nw_n(j/n)\widehat\Gamma_{\mathrm{DIPW},i(j)}.
\end{equation}
\end{enumerate}

The computational cost is $K$ fits of the learner and one least-squares problem with two coefficients. Confidence intervals come from half-sampling the estimated DIPW scores (Section~\ref{subsec:halfsample}).

\section{Asymptotic Theory}\label{sec:theory}

The DIPW RATE estimator of Section~\ref{subsec:dipwscoreestimation} replaces the denoiser and its coefficients in Definition~\ref{def:oracle_dipw} by estimates. This section shows that the resulting errors are asymptotically negligible, so the estimator inherits the expansion of Lemma~\ref{lem:oracle_rate} and both properties of Proposition~\ref{prop:oracle_projection}, with $B$ replaced by the limit of the fitted denoiser.

\subsection{Conditions}\label{subsec:conditions}

The theory needs neither consistency of the fitted denoiser for $B^*$ nor a rate of convergence, only convergence to some limit. To measure it, for a vector function $f$ that may depend on the training data $\cT_k$ of fold $k$, write
\[
\norm{f}_{P,s\mid\cT_k}
=\left[\E\{\|f(X)\|^s\mid\cT_k\}\right]^{1/s},
\]
where $X$ is a new observation independent of the training data, so $f$ is held fixed. For $s=2$, this is the root mean square of $\|f(X)\|$; for $s=\infty$, it is the largest value of $\|f(X)\|$, ignoring events of probability zero.

\begin{assumption}[Convergence of the fitted denoiser]\label{ass:nuisance}
For some $s\in(2,\infty]$, or $s=2$ when $w$ is the QINI weight,
\[
\max_{1\le k\le K}\|\widehat H_{-k}-H_0\|_{P,s\mid\cT_k}=o_p(1),
\]
where $H_0=(1,B_0)'$ for a deterministic function $B_0$; that is, $\widehat B_{-k}$ converges to $B_0$.
\end{assumption}

The limit $B_0$ need not equal $B^*$ or any outcome regression. AUTOC needs slightly more than $L_2$ convergence because its rank weights are unbounded.

\begin{assumption}[Moments and full rank]\label{ass:projection}
$\E(Y_i^4)<\infty$, $\E\|H_0(X_i)\|^4<\infty$, and the matrix $\E[w(U_i)^2W_i^2H_0(X_i)H_0(X_i)']$ is positive definite.
\end{assumption}

The matrix is positive definite if and only if $B_0(X_i)$ is not almost surely constant. Set $\gamma_0=(a_{B_0},c_{B_0})'$, the coefficients of Definition~\ref{def:oracle_dipw} for $B=B_0$, and
\[
\Gamma_{\mathrm{DIPW},i}^0=W_i\{Y_i-\gamma_0'H_0(X_i)\}.
\]

\subsection{The limit distribution}

Let $\psi_{\mathrm{DIPW},i}=\psi_i(\Gamma^0_{\mathrm{DIPW}})$ and $V_{\mathrm{DIPW}}=V(\Gamma^0_{\mathrm{DIPW}})$.

\begin{theorem}[Asymptotic normality of DIPW]\label{thm:main}
Suppose Assumptions~\ref{assum:unconf}--\ref{assum:known}, \ref{ass:profile}, \ref{ass:nuisance}, and~\ref{ass:projection} hold. Then
\begin{align}
\sqrt n\{\widehat\theta_{\mathrm{DIPW}}-\theta_w(S)\}
&=\frac1{\sqrt n}\sum_{i=1}^n\psi_{\mathrm{DIPW},i}+o_p(1),\label{eq:main_alr}\\
\sqrt n\{\widehat\theta_{\mathrm{DIPW}}-\theta_w(S)\}
&\rightsquigarrow N(0,V_{\mathrm{DIPW}}),
\qquad
V_{\mathrm{DIPW}}=\Veff+\wnorm{B^*-\Pi_{H_0}B^*}^2 .\label{eq:main_clt}
\end{align}
Moreover, the coefficients are consistent and the error of the estimated scores is negligible:
\begin{align}
\widehat\gamma&\xrightarrow p\gamma_0,\label{eq:gamma_consistency}\\
\frac1{\sqrt n}\sum_{j=1}^nw_n(j/n)
\{\widehat\Gamma_{\mathrm{DIPW},i(j)}-\Gamma_{\mathrm{DIPW},i(j)}^0\}&=o_p(1).\label{eq:main_remainder}
\end{align}
\end{theorem}

Theorem~\ref{thm:main} requires no rate of convergence: the denoiser may converge slowly and to a limit other than $B^*$, and the variance then exceeds the bound by exactly the squared distance from $B^*$ to the affine functions of the limit. Because the propensity is set by design, the IPW weight has mean zero given the covariates. Errors in the fitted denoiser enter the score multiplied by this weight, so they add no bias and become negligible as the denoiser converges. For RATEs, these errors are also multiplied by rank weights that are estimated from the same sample and, under AUTOC, unbounded, and Appendix~\ref{app:proof_main} shows that they remain negligible. The coefficients need only be consistent, so they can be estimated on the same sample that determines the rank weights.

To compare DIPW with estimators that subtract the fitted denoiser with fixed coefficients, fix $\eta\in\R^{2}$ and define
\[
\widehat\theta_\eta=\frac1n\sum_{i=1}^n w_{n,i}W_i(Y_i-\eta'\widehat H_i),
\qquad \Gamma_{\eta,i}^0=W_i\{Y_i-\eta'H_0(X_i)\},
\qquad V_\eta=V(\Gamma^0_\eta).
\]
IPW fixes both coefficients at zero, $\eta=(0,0)'$, and AIPW fixes the coefficient on the fitted denoiser at one, $\eta=(0,1)'$; with the fitted denoiser $(1-p)\widehat m_1+p\widehat m_0$, the latter is the usual AIPW estimator with arm-specific regressions $\widehat m_1$ and $\widehat m_0$. Write $V_{\mathrm{IPW}}$ and $V_{\mathrm{AIPW}}$ for the corresponding values of $V_\eta$.

\begin{corollary}[Efficiency and no harm for the feasible estimator]\label{cor:variance}
Under the conditions of Theorem~\ref{thm:main}, if $B^*=a+cB_0$ almost surely for some $a,c\in\R$, then $V_{\mathrm{DIPW}}=\Veff$, and DIPW is asymptotically equivalent to the RATE estimator with the score $\Gamma(B^*)$ and the same empirical ranks. For every $\eta\in\R^{2}$,
\[
\sqrt n\{\widehat\theta_\eta-\theta_w(S)\}
=\frac1{\sqrt n}\sum_{i=1}^n\psi_i(\Gamma^0_\eta)+o_p(1),\qquad
V_\eta-V_{\mathrm{DIPW}}=\wnorm{\eta'H_0-\Pi_{H_0}B^*}^2\ \ge0 .
\]
In particular, $V_{\mathrm{DIPW}}\le\min(V_{\mathrm{IPW}},V_{\mathrm{AIPW}})$.
\end{corollary}

For AIPW, $V_{\mathrm{AIPW}}=\Veff+\wnorm{B_0-B^*}^2$, so Proposition~\ref{prop:aipw_ipw} applies with $B=B_0$, and AIPW attains the bound when the fitted denoiser converges to $B^*$. The comparison also covers coefficients estimated by any other method, such as those of the unweighted version of the DIPW regression: if $\widehat\eta$ converges in probability to some $\bar\eta$, then $\widehat\theta_{\widehat\eta}$ is asymptotically equivalent to $\widehat\theta_{\bar\eta}$, so its asymptotic variance $V_{\bar\eta}$ is at least $V_{\mathrm{DIPW}}$ (Appendix~\ref{app:proof_main}).

\subsection{Half-sample inference}\label{subsec:halfsample}

For inference, we use the half-sample bootstrap of \citet[Lemma~4 and Corollary~5]{yadlowsky2025evaluating}; see also \citet{politis1999subsampling}. We extend their theory to a case of practical value: the DIPW scores are computed only once on the full sample, and the replicates do not repeat this step. Since we recommend learning the denoiser by machine learning, relearning it in every replicate would be computationally costly. With this extension, inference stays inexpensive even with flexible learners: each replicate only re-ranks its half of the observations and takes a rank-weighted average of their scores. The following corollary establishes the validity of this bootstrap.

\begin{corollary}[Half-sample inference]\label{cor:halfsample}
Under the conditions of Theorem~\ref{thm:main}, suppose $V_{\mathrm{DIPW}}>0$. Independently of the evaluation data and fitting randomization, draw a simple random subset $J$ of size $n_h=\lfloor n/2\rfloor$. Let $w_{n_h,J,i}$ denote the sample rank weight recomputed within $J$. Retain the full-sample scores and set
\[
\widehat\theta_{\mathrm{DIPW}}^*
=\frac1{n_h}\sum_{i\in J}w_{n_h,J,i}\widehat\Gamma_{\mathrm{DIPW},i},
\qquad
Z_n^*=\sqrt n(\widehat\theta_{\mathrm{DIPW}}^*-\widehat\theta_{\mathrm{DIPW}}),
\]
and let $c^*_\beta$ be the $\beta$-quantile of $Z_n^*$ conditional on the evaluation sample and its fitting randomization.
\begin{enumerate}[label=(\roman*)]
\item $Z_n^*\rightsquigarrow N(0,V_{\mathrm{DIPW}})$ conditionally in probability.
\item For $\alpha\in(0,1)$, the percentile interval $[\widehat\theta_{\mathrm{DIPW}}+c^*_{\alpha/2}/\sqrt n,\ \widehat\theta_{\mathrm{DIPW}}+c^*_{1-\alpha/2}/\sqrt n]$ contains $\theta_w(S)$ with probability converging to $1-\alpha$.
\end{enumerate}
\end{corollary}

Appendix~\ref{app:proof_halfsample} proves the corollary.

\section{DIPW with Multiple Denoisers}\label{sec:several}

An analyst often has several candidate denoisers, and which one is best depends on the data and on the RATE. DIPW can use all of them at once.

Let $d\ge0$ and $H=(1,B_1,\ldots,B_d)'$, with $H=(1)$ when $d=0$. Suppose the matrix $G_H=\E\{w(U)^2W^2H(X)H(X)'\}$ is positive definite, as Assumption~\ref{ass:projection} requires of $H_0$. For QINI and AUTOC, this excludes only a denoiser that is almost surely constant or an affine function of the others, so correlated denoisers are allowed. The coefficients $\gamma_H$ then minimize $\E[w(U)^2W^2\{Y-\gamma'H(X)\}^2]$ over $\gamma\in\R^{d+1}$, and the DIPW score is
\begin{equation}\label{eq:several_dipw}
\Gamma_{H,i}=W_i\{Y_i-\gamma_H'H(X_i)\}=\Gamma_i(\proj B^*),
\end{equation}
where $\proj B^*$ is the projection of $B^*$ onto $\operatorname{span}(H)=\{\gamma'H:\gamma\in\R^{d+1}\}$ in $\wnorm{\cdot}$, so $\Gamma_H$ depends on $H$ only through $\operatorname{span}(H)$. With one denoiser, this is Definition~\ref{def:oracle_dipw}. In terms of Figure~\ref{fig:geometry}, more denoisers enlarge the plane to $\operatorname{span}(H)$, which can only bring DIPW closer to $B^*$.

\begin{proposition}[Multiple denoisers]\label{prop:several}
Let $H=(1,B_1,\ldots,B_d)'$ with $d\ge0$, where $\wnorm{B_j}<\infty$ for each $j$ and $G_H$ is positive definite. Under the conditions of Theorem~\ref{thm:efficiency} and Assumption~\ref{assum:known}, the following hold.
\begin{enumerate}[label=(\roman*)]
\item \emph{No harm.} For every $\gamma\in\R^{d+1}$,
\[
V\{\Gamma(\gamma'H)\}-V(\Gamma_H)=\wnorm{\gamma'H-\proj B^*}^2\ \ge0,
\qquad
V(\Gamma_H)=\Veff+\wnorm{B^*-\proj B^*}^2 .
\]
In particular, for $d\ge1$,
\[
V(\Gamma_H)\;\le\;\min_{1\le j\le d}V\big(\Gamma_{(1,B_j)}\big)
\;\le\;\min\Big[V(Y^\dagger),\ \min_{1\le j\le d}V\{\Gamma(B_j)\}\Big].
\]
\item \emph{Efficiency.} $V(\Gamma_H)=\Veff$ if and only if $B^*=\gamma'H$ almost surely for some $\gamma\in\R^{d+1}$; then $\psi_i(\Gamma_H)$ is the efficient influence function of Theorem~\ref{thm:efficiency}(i).
\end{enumerate}
\end{proposition}

Part (i) extends the no-harm guarantee to several denoisers: DIPW with all of them is at least as precise as IPW, as AIPW with any one of them, and as DIPW with any one of them. By part (ii), DIPW can attain the bound even if none of the denoisers is close to $B^*$ on its own. In practice, the analyst can therefore combine a simple denoiser that needs no fitting, such as a pretreatment measure, with a flexible outcome regression fitted by machine learning. The first helps even in small experiments, and the second captures more of the signal as the sample grows. There is no need to choose between them: DIPW learns the combination that minimizes the variance, and in Section~\ref{subsec:app_small} it generally matches or improves on DIPW with the better one across subsample sizes. The algorithm of Section~\ref{subsec:dipwscoreestimation} extends directly: each denoiser enters the regression in Step~4 as an additional component of $\widehat H_i$, with $\gamma\in\R^{d+1}$, and a denoiser that must be learned is cross-fitted as in Step~2. Theorem~\ref{thm:general} in Appendix~\ref{app:proof_main} extends Theorem~\ref{thm:main} and Corollaries~\ref{cor:variance} and~\ref{cor:halfsample} to any fixed number $d$ of denoisers whose limits are not affine functions of one another.

\section{Simulation}\label{sec:simu}

\subsection{Design}\label{subsec:design}

The simulation checks whether the half-sample intervals cover the target and measures how much shorter DIPW intervals are than IPW intervals and than AIPW intervals. We use the low signal-to-noise design of \citet{guan2025denoised}. There are 50 independent covariates, with $X_{i1},\ldots,X_{i30}\sim\mathrm{Unif}(0,1)$ and $X_{i31},\ldots,X_{i50}\sim N(0,1)$, and
\begin{equation*}
\begin{aligned}
Y_i&=f(X_i)+T_i\tau(X_i)+\epsilon_i,\\
f(X_i)&=5\Big[\sin(\pi X_{i1}X_{i2})+2(X_{i3}-0.5)^2+X_{i4}+0.5X_{i5}+2\log\{1+\exp(X_{i31}+X_{i32}+X_{i33})\}\Big]\\
&\qquad+\max(0,X_{i31}+X_{i32}+X_{i33})+\max(0,X_{i34}+X_{i35}),\\
\tau(X_i)&=0.5(X_{i1}+X_{i2})+X_{i4}+\tfrac13X_{i32}+2X_{i40},
\end{aligned}
\end{equation*}
where $\epsilon_i\sim N(0,1)$ and $T_i\sim\mathrm{Bernoulli}(p)$ independently, with $p=0.5$ or $p=0.2$. The prognostic component $f$ accounts for 95--97\% of the variance of $Y_i$ and the treatment term for less than 2\%.

For each value of $p$, the rule is a causal forest \citep{wager2018causalforest} fitted to a separate sample of 3,000 observations. We then draw 500 evaluation samples of size $n=3{,}000$ and estimate the AUTOC and the Qini coefficient of the rule with three scores: IPW, AIPW with regression forests fitted separately to the two arms, and DIPW with a pooled regression forest. The forests are grown with the \texttt{grf} package \citep{athey2019grf} with its default settings and 500 trees, and the denoisers are cross-fitted with $K=5$ folds (Section~\ref{subsec:dipwscoreestimation}). All intervals are 95\% half-sample percentile intervals from 1,000 replicates (Corollary~\ref{cor:halfsample}). The target RATE is computed from the true $\tau$ on $10^6$ covariate draws.

\subsection{Results}\label{subsec:mc_results}

\begin{table}[!htbp]
\centering
\caption{Coverage and average length of nominal 95\% half-sample percentile intervals}
\label{tab:rate_coverage_ci}
\small
\setlength{\tabcolsep}{10pt}
\begin{tabular}{lrrrr}
\toprule
& \multicolumn{2}{c}{AUTOC} & \multicolumn{2}{c}{Qini coefficient}\\
\cmidrule(lr){2-3}\cmidrule(lr){4-5}
Score & Coverage & Length & Coverage & Length\\
\midrule
\multicolumn{5}{l}{\textit{$p=0.5$}}\\[2pt]
IPW & 0.944 & 2.969 & 0.938 & 0.855\\
AIPW & 0.948 & 0.652 & 0.948 & 0.201\\
DIPW & 0.952 & 0.527 & 0.946 & 0.158\\
\midrule
\multicolumn{5}{l}{\textit{$p=0.2$}}\\[2pt]
IPW & 0.950 & 4.269 & 0.954 & 1.121\\
AIPW & 0.952 & 1.185 & 0.950 & 0.323\\
DIPW & 0.942 & 0.779 & 0.946 & 0.227\\
\bottomrule
\end{tabular}
\begin{minipage}{\linewidth}\footnotesize
\vspace{5pt}
\textit{Notes:} 500 evaluation samples of 3,000 observations. Each interval uses 1,000 half-sample replicates. Each score uses its own denoiser: AIPW uses regression forests fitted separately to the two arms, and DIPW uses the pooled regression forest.
\end{minipage}
\end{table}

In Table~\ref{tab:rate_coverage_ci}, coverage is close to the nominal level for all three scores: it ranges from 93.8\% to 95.4\%, within two Monte Carlo standard errors of 95\% (one standard error is about 1 percentage point with 500 replications).

Adjustment shortens the intervals substantially, consistent with the variance reduction that \citet[Section~4]{yadlowsky2025evaluating} report for AIPW over IPW scores. IPW intervals are 4.9--5.6 times as long as those of DIPW, so IPW would need an evaluation sample roughly 24--32 times as large to match the precision of DIPW.

DIPW gives the shortest intervals for both RATEs and both values of $p$: 19--21\% shorter than those of AIPW at $p=0.5$ and 30--34\% shorter at $p=0.2$, so AIPW would need an evaluation sample 1.5--2.3 times as large to match the precision of DIPW. Two features contribute to this advantage. The pooled forest learns from all 3,000 observations, whereas at $p=0.2$ the AIPW denoiser $B_m$ puts weight $0.8$ on a forest fitted to the roughly 600 treated observations. The DIPW regression also rescales the forest predictions, with the coefficient on $\widehat\mu$ averaging 1.23--1.29.

\section{Application: Targeting a Water-Conservation Letter}\label{sec:application}

A water utility with a limited budget for conservation letters wants them to reach the households that would save the most water. A prioritization rule decides whom to mail first, and its RATEs measure its gain: how much more water it saves than mailing at random, averaged over budgets. In a large field experiment in metropolitan Atlanta, such letters saved the most water among heavy users \citep{ferraroPrice2013}, which suggests a simple rule: mail last summer's heaviest users first. Before adopting this rule, the utility needs to know whether its gain is real. An experiment can show this only if it estimates the rule's RATEs precisely enough, so we compare the precision of the RATE estimates built on IPW, AIPW, and DIPW scores, both in the full experiment (Section~\ref{subsec:app_full}) and in subsamples that mimic smaller experiments (Section~\ref{subsec:app_small}).

\subsection{The experiment}\label{subsec:app_experiment}

\citet{ferraroPrice2013} ask whether letters without financial incentives can reduce residential water use, and for whom. In May 2007, the Cobb County Water System in metropolitan Atlanta randomly assigned households to a control group, which received no letter, or to one of three treatment groups, each mailed a letter. The letters built on one another: the first gave conservation tips, the second added an appeal to save water, and the third, the strongest, also compared the household's summer use with the county median. On average, the strongest letter reduced summer use by 4.8\% \citep{ferraroPrice2013}, most of all among heavy users \citep{ferraroMiranda2013}. Ferraro and Price estimate that mailing only the households whose past use was at or above the median would have achieved 88\% of the savings at 65\% of the total cost. For home energy reports, which compare a household's electricity use with its neighbors', \citet{gerardenYang2023} predict that targeting mainly by past use would roughly double the savings. We evaluate the rule these studies suggest and show how much precision DIPW gains in small experiments.

We use the control group and the treatment group mailed the strongest letter, whose targeting Ferraro and Price assess. Dropping one route on which no household received this letter leaves 83,316 households on 389 meter-reading routes. The treatment indicator $T_i$ is one for the 11,676 households mailed the letter and zero for the 71,640 control households. Households were assigned within routes, so the propensity $p_i$ is the mailed share on the household's route, between 0.130 and 0.145. The outcome $Y_i$ is water use on the four monthly bills from July to October 2007, in thousands of gallons, with its sign reversed. The letter aims to reduce use, so with this sign a positive effect is water saved, and a rule that mails the largest savers first has positive RATEs. The covariates $X_i$ are the household's route, which determines $p_i$, and the eleven monthly bills from June 2006 to April 2007, all from before the mailing. We write $Y_i^{\mathrm{pre}}$ for last summer's use, on the four bills from July to October 2006, with its sign reversed like $Y_i$.

\subsection{The rule and the scores}\label{subsec:app_scores}

The rule $S$ ranks households by last summer's use, the heaviest first, $S(X_i)=-Y_i^{\mathrm{pre}}$. It extends the median split of Ferraro and Price to every budget. We evaluate it with two RATEs, the Qini coefficient and the AUTOC, which weight each household's effect by its rank (Section~\ref{sec:rate}). The weights of the Qini coefficient fall linearly down the ranking, whereas those of the AUTOC grow without bound at the top, so the AUTOC depends more on the households ranked first.

We compare six scores of the form $\Gamma_i=W_i(Y_i-B_i)$, with $W_i=(T_i-p_i)/\{p_i(1-p_i)\}$ as in Section~\ref{subsec:adjusted}. IPW subtracts nothing and AIPW subtracts a denoiser with its coefficient fixed at one, whereas DIPW learns the coefficients on one or two denoisers from the data (Table~\ref{tab:scores}).
\begin{table}[!htbp]
\centering
\caption{The six scores compared, each of the form $\Gamma_i=W_i(Y_i-B_i)$}
\label{tab:scores}
\small
\begin{tabular}{@{}ll@{}}
\toprule
Score & $B_i$\\
\midrule
IPW & $0$\\
AIPW with last summer's use & $Y_i^{\mathrm{pre}}$\\
AIPW with estimated outcome regressions & $(1-p_i)\,\widehat m_1(X_i)+p_i\,\widehat m_0(X_i)$\\
\addlinespace[3pt]
DIPW with last summer's use & $\widehat a+\widehat c\,Y_i^{\mathrm{pre}}$\\
DIPW with an estimated outcome regression & $\widehat a+\widehat c\,\widehat\mu(X_i)$\\
DIPW with two denoisers & $\widehat a+\widehat c_1\widehat\mu(X_i)+\widehat c_2Y_i^{\mathrm{pre}}$\\
\bottomrule
\end{tabular}
\end{table}
AIPW with last summer's use makes the common pretest--posttest adjustment of subtracting pretreatment water use from the outcome \citep{yangTsiatis2001}, as an earlier RATE analysis of this experiment did \citep{jerzakVashisthaDaoud2024}. AIPW with estimated outcome regressions fits one regression to each arm, $\widehat m_1$ and $\widehat m_0$, whereas DIPW fits one, $\widehat\mu$, to both arms together. All three regressions are random forests on the eleven bills and last summer's use, grown as in Section~\ref{sec:simu}. DIPW learns its coefficients by the weighted least-squares fit of Section~\ref{subsec:dipwscoreestimation}, extended to two denoisers in Section~\ref{sec:several}, with the squared rank weights of the chosen RATE as weights. All intervals are 95\% half-sample percentile intervals (Corollary~\ref{cor:halfsample}).

Because the experiment is large, we can mimic smaller experiments by drawing subsamples from it without replacement: 500 of size 1,000, 500 of size 3,000, and 200 of size 10,000. We refit all forests in each subsample and measure a score's precision at each size by the standard deviation of its estimates across subsamples. We express differences in precision as differences in sample size. Standard errors shrink with the square root of the sample size, so if a score's standard error is $r>1$ times that of another, the other score reaches the same precision with a sample smaller by a fraction $1-1/r^2$.

\subsection{Results from the full experiment}\label{subsec:app_full}

The six scores give similar point estimates of the Qini coefficient, from 0.33 to 0.40 thousand gallons per household, but differ widely in precision (Table~\ref{tab:app}, Panel A). The interval of DIPW with two denoisers is 62\% shorter than that of IPW and 28\% shorter than that of AIPW with last summer's use. Mailing a random fraction $u$ of the households saves $u$ times the average effect of 1.73 thousand gallons per household, or 0.86 on average over budgets. DIPW with two denoisers estimates that the rule saves 0.40 more, or 46\% more water than mailing at random.

For the AUTOC (Panel B), the score decides whether the experiment shows the rule's gain at all. The intervals of IPW and of AIPW with last summer's use contain zero. DIPW with last summer's use gives an interval that excludes zero, as do the other two DIPW scores and AIPW with estimated outcome regressions. DIPW with two denoisers estimates that, averaged over budgets, the rule almost doubles the water saved per letter: 1.62 thousand gallons more than the 1.73 saved by a letter mailed at random.

\begin{table}[t]
\centering
\caption{Estimates in the full experiment and precision in smaller experiments}
\label{tab:app}
\small
\setlength{\tabcolsep}{4pt}
\begin{tabular}{@{}lcc@{\hspace{10pt}}ccc@{}}
\toprule
& \multicolumn{2}{c}{Full experiment} & \multicolumn{3}{c}{Subsamples of size $n$}\\
\cmidrule(r{8pt}){2-3}\cmidrule{4-6}
& & & \multicolumn{3}{c}{SD relative to DIPW}\\
& & & \multicolumn{3}{c}{with two denoisers}\\
Score & Estimate & 95\% interval & $n=1{,}000$ & 3,000 & 10,000\\
\midrule
\multicolumn{6}{@{}l}{\textbf{A. Qini coefficient}}\\
\quad IPW & 0.33 & [0.02, 0.64] & 2.68 & 2.60 & 2.48\\
\quad AIPW with last summer's use & 0.37 & [0.21, 0.54] & 1.27 & 1.31 & 1.24\\
\quad AIPW with estimated outcome regressions & 0.40 & [0.28, 0.53] & 1.25 & 1.14 & 1.05\\
\addlinespace[3pt]
\quad DIPW with last summer's use & 0.38 & [0.25, 0.51] & 1.03 & 1.03 & 1.00\\
\quad DIPW with an estimated outcome regression & 0.40 & [0.28, 0.52] & 1.11 & 1.05 & 0.99\\
\quad DIPW with two denoisers & 0.40 & [0.28, 0.52] & 1 & 1 & 1\\
\addlinespace[2pt]
\quad \textit{SD of DIPW with two denoisers} &  &  & 0.57 & 0.32 & 0.17\\
\midrule
\multicolumn{6}{@{}l}{\textbf{B. AUTOC}}\\
\quad IPW & 1.75 & [$-$0.33, 3.81] & 2.91 & 2.71 & 2.38\\
\quad AIPW with last summer's use & 1.21 & [$-$0.09, 2.53] & 1.70 & 1.54 & 1.40\\
\quad AIPW with estimated outcome regressions & 1.76 & [0.75, 2.70] & 1.77 & 1.48 & 1.28\\
\addlinespace[3pt]
\quad DIPW with last summer's use & 1.49 & [0.52, 2.39] & 1.06 & 1.04 & 1.00\\
\quad DIPW with an estimated outcome regression & 1.74 & [0.80, 2.61] & 1.43 & 1.23 & 1.13\\
\quad DIPW with two denoisers & 1.62 & [0.70, 2.48] & 1 & 1 & 1\\
\addlinespace[2pt]
\quad \textit{SD of DIPW with two denoisers} &  &  & 3.10 & 2.04 & 1.12\\
\bottomrule
\end{tabular}
\begin{minipage}{\linewidth}\footnotesize
\vspace{5pt}
\textit{Notes:} Thousands of gallons per household (Panel A) and per letter (Panel B). Full-experiment intervals use 9,999 half-sample replicates. SD is the standard deviation of a score's estimates across subsamples. Percentages in the text are computed from unrounded values. A ratio $r$ above one means that the score is less precise than DIPW with two denoisers, which reaches the same precision with a sample smaller by a fraction $1-1/r^2$. Dividing one score's ratio by another's gives the ratio of their SDs.
\end{minipage}
\end{table}

AIPW with last summer's use shortens the IPW interval by 47\% for the Qini coefficient and by 37\% for the AUTOC, but it fixes the coefficient on last summer's use at one. Because water use regresses to the mean, the coefficient that best predicts this summer's use is below one. Among control households, a thousand gallons more last summer predicts only 0.71 thousand gallons more this summer. The pull toward the mean is strongest at the top: the heaviest tenth of control households used 108 thousand gallons on average last summer and 85 this summer. This decline, which happens without any letter, is nearly five times the 4.9 thousand gallons that the letter saved per household in that tenth. With a coefficient of one, AIPW with last summer's use leaves this predictable decline in its score. The decline is the same in both arms on average, so it adds noise but no bias. DIPW with last summer's use learns the coefficient instead: 0.65 for the Qini coefficient and 0.59 for the AUTOC, which weights the top of the ranking most, where the pull toward the mean is strongest.

Learning the coefficient gives an interval 22\% shorter than that of AIPW with last summer's use for the Qini coefficient, the equivalent of a 39\% smaller sample. Theorem~\ref{thm:efficiency} explains why: an error in the denoiser adds to the variance in proportion to the squared rank weight where it occurs. With a coefficient of one, the errors are largest for the heavy users, whom the rule ranks at the top, where the rank weights are large. DIPW learns its coefficients with the same squared rank weights, so its fit gives the most weight to the households whose errors count most.

\subsection{Precision gains in smaller experiments}\label{subsec:app_small}

At every subsample size and for both RATEs, the three DIPW scores have the three smallest standard deviations of the six (Table~\ref{tab:app}). DIPW's advantage over AIPW with estimated outcome regressions grows as the subsamples get smaller, and its advantage over AIPW with last summer's use holds at every size. DIPW is therefore especially valuable in small experiments: they are common in practice, and precision is scarcest there.

The two denoisers are informative but can be far from the optimal denoiser. Because water use regresses to the mean, last summer's use only partly predicts this summer's use; outcome regressions fitted by nonparametric methods such as random forests are potentially poorly estimated in small samples. AIPW adjusts with these denoisers directly, whereas DIPW learns their coefficients by least squares weighted by the squared rank weights, bringing the adjustment as close to the optimal denoiser as these denoisers allow. With last summer's use as its denoiser, DIPW would reach the precision of AIPW with the same denoiser using a 34--39\% smaller sample for the Qini coefficient and a 49--61\% smaller sample for the AUTOC. In subsamples of 1,000, DIPW with two denoisers would reach the precision of AIPW with estimated outcome regressions using a 36\% smaller sample for the Qini coefficient and a 68\% smaller sample for the AUTOC; even DIPW with last summer's use alone would do so using 32\% and 64\% smaller samples, respectively. The better of the two denoisers depends on the size of the experiment, but the analyst need not choose: in line with Proposition~\ref{prop:several}, DIPW with two denoisers generally matches or improves on DIPW with the better one across subsample sizes, with larger gains in smaller subsamples.

A more precise score detects the same gain in a smaller experiment. Suppose that the rule's Qini coefficient is 0.40 thousand gallons per household, as estimated here, and that standard errors shrink with the square root of the sample size from their full-experiment values. To detect this gain with 80\% power in a two-sided test at the 5\% level, DIPW with two denoisers would need a sample of about 15,600. This is 47\% smaller than the 29,300 that AIPW with last summer's use would need, and 85\% smaller than the 105,200 that IPW would need, more than the whole experiment.

The same reasoning applies beyond water use. Many prioritization rules rank individuals by a noisy pretreatment measure of the outcome, such as last period's use, spending, or test score. Such rules put first the individuals whose outcomes regress most toward the mean, so subtracting this measure with a coefficient of one leaves the largest errors where the rank weights are large. An analyst with such a measure should use it as a denoiser in DIPW, which learns its coefficient: by the no-harm guarantee (Corollary~\ref{cor:variance}), DIPW then asymptotically matches or improves on the more precise of IPW and AIPW with this measure.

\section{Conclusion}
\label{sec:conclusion}

We have derived the efficiency bound for rank-weighted average treatment effects (RATEs). In randomized experiments, the asymptotic variance of a RATE estimator that subtracts a denoiser from the outcome before inverse probability weighting (IPW) exceeds this bound by exactly the squared rank-weighted distance between the denoiser and the optimal denoiser. These results answer the two questions: the bound shows how precise a RATE estimator can be, and the distance shows when covariate adjustment reduces its variance. In particular, augmented IPW (AIPW) is more precise than IPW if and only if its denoiser is closer to the optimal denoiser than the zero function is, a condition that can hold for one RATE and fail for another. Our proposed DIPW estimator starts from a denoiser $B$ and learns its coefficients from the data to minimize this distance. Asymptotically, it attains the bound whenever the optimal denoiser is an affine function of $B$, and it matches or improves on the more precise of IPW and AIPW with the same $B$. When the propensity is known, neither property requires a rate condition on the fitted denoiser. When several candidate denoisers are available, DIPW with all of them asymptotically matches or improves on DIPW with any one of them, so the analyst need not choose among them.

In a field experiment with water-conservation letters, DIPW with pretreatment water use as its denoiser gave an AUTOC interval that excluded zero, whereas the intervals of IPW and of AIPW with the same denoiser contained it. DIPW would reach the precision of this AIPW with a 34--61\% smaller sample, and its advantage over AIPW with estimated outcome regressions was largest in small experiments, where precision is scarcest.

Two extensions remain. First, with many candidate denoisers, the DIPW regression can be penalized. Second, comparing two rules, or several points on the TOC curve, calls for joint inference, for which the influence functions of Lemma~\ref{lem:oracle_rate} are the starting point. 

\clearpage
\begingroup
\small
\setstretch{1.05}
\bibliographystyle{chicago}
\bibliography{references}
\endgroup

\clearpage
\appendix
\paragraph{Guide to the appendices.}
The proofs follow one chain. Appendix~\ref{app:oracle} shows that the RATE
estimator with any fixed score that satisfies \eqref{eq:score_condition} and
has a finite fourth moment is asymptotically linear, with a rank term that does
not depend on the score (Lemma~\ref{lem:oracle_rate}).
Appendix~\ref{app:proofs_dipw} derives the efficiency bound from the pathwise
derivative of $\theta_w(S)$ and shows that the DIPW regression is a projection
(Sections~\ref{sec:dipw} and~\ref{sec:several}). Appendix~\ref{app:proof_main}
shows that the errors from estimating the denoisers and the coefficients are
negligible whenever the fitted denoisers converge, with no rate required
(Theorems~\ref{thm:main} and~\ref{thm:general}), and Appendix~\ref{app:proof_halfsample} applies the
same argument to half-samples (Corollary~\ref{cor:halfsample}).

\section{Linearization with Empirical Ranks (Lemma~\ref{lem:oracle_rate})}\label{app:oracle}

This appendix proves Lemma~\ref{lem:oracle_rate}. Assumption~\ref{ass:rate}
lists what the proof uses about the rank weight, the effect profile, and the
score.
The proof splits $\sqrt n(\widehat\theta_w^{\Gamma}-\theta_w)$ into the four parts of
\eqref{eq:oracle_decomp}: the average of $w(U_i)\{\Gamma_i-\bar\tau(U_i)\}$,
which uses the population ranks and weights; an $L$-statistic in
$U_1,\ldots,U_n$, which the theory of \citet[Section~19.1]{ShorackWe09}
linearizes into the average of $A(U_i)$, the part of the influence function
that depends on observation $i$ only through $U_i$; and two remainders, one
from the finite grid of sample weights and one from using sample weights in
place of $w(U_i)$ in the residual average.

\paragraph{Conventions.}
The rule $S$ is a fixed function; for a rule learned on an independent training
sample, all results hold conditionally on that sample. Let
$U_{(1)}\le\cdots\le U_{(n)}$ be the order statistics of $U_1,\ldots,U_n$, so
that $U_{(j)}=U_{i(j)}$ carries the sample rank weight $w_{n,i(j)}=w_n(j/n)$.
For a score $\Gamma_i$ satisfying \eqref{eq:score_condition}, write
$e_i=\Gamma_i-\bar\tau(U_i)$ for the score residual and
$\sigma_e^2(u)=\Var(e_i\mid U_i=u)$. We use the left-continuous versions of $\bar\tau_\pm$, which changes no
almost-sure statement. Let $d\bar\tau$ be the signed
Lebesgue--Stieltjes measure of $\bar\tau$ on $(0,1)$. Throughout the appendices, $C$ denotes
a generic finite constant whose value may change from line to line, and
$\|\cdot\|$ is the Euclidean norm of a vector and the Frobenius norm of a
matrix.

\begin{assumption}[Rank regularity]\label{ass:rate}
The following conditions hold.
\begin{enumerate}[label=(\roman*)]
\item \emph{Growth and smoothness.} The weight $w$ is continuously differentiable on $(0,1)$, and $\bar\tau=\bar\tau_+-\bar\tau_-$ for nondecreasing functions $\bar\tau_\pm$ on $(0,1)$. For constants $M<\infty$, $b,\delta\ge0$ with $b+\delta<1/2$,
$$
|w(u)|\le M\{u(1-u)\}^{-b},\qquad
|w'(u)|\le M\{u(1-u)\}^{-b-1},\qquad
|\bar\tau_\pm(u)|\le M\{u(1-u)\}^{-\delta}.
$$
\item \emph{Finite grid.} The endpoint value $w(1)$ is finite, and for some $r>2$ with $r\delta<1$ and $r'=r/(r-1)$,
\begin{equation}
\limsup_{n\to\infty}\sum_{j=1}^n
|w_n(j/n)-w(j/n)|^{r'}<\infty.
\label{eq:rate_grid_diff_main}
\end{equation}
\item \emph{Random ranks.} $\E\{w(U_i)^2e_i^2\}<\infty$ and
\begin{equation}
\E\left[\frac1n\sum_{i=1}^n
\{w_{n,i}-w(U_i)\}^2\sigma_e^2(U_i)\right]\longrightarrow0.
\label{eq:rate_weight_residual_main}
\end{equation}
\end{enumerate}
\end{assumption}

Condition (i) is the growth condition for $L$-statistics of
\citet[Section~19.1]{ShorackWe09}; because $b+\delta<1/2$, it makes $\theta_w$
and $\rho_w$ finite (for finiteness alone, $b+\delta<1$ suffices). Conditions (ii) and (iii) control the finite-grid and
random-rank remainders.

\paragraph{The function $A$.}
Define, for $u\in(0,1)$,
\begin{equation}\label{eq:rank_term_centered}
A(u)=-\int_0^1\{\ind(u<v)-v\}\,w(v)\,d\bar\tau(v).
\end{equation}
The integrand is dominated near $v=0$ by $v|w(v)|\,|d\bar\tau|(v)$ and near
$v=1$ by $(1-v)|w(v)|\,|d\bar\tau|(v)$, so $A(u)$ is finite by Lemma~1 of
\citet[p.~663]{ShorackWe09}, and their equations (26) and (27) give
$\E\{A(U_i)\}=0$ and $\Var\{A(U_i)\}<\infty$ because $b+\delta<1/2$.
Lemma~\ref{lem:ibp} shows that $A=w\bar\tau-\theta_w+\rho_w$ almost everywhere,
so that $\psi_i(\Gamma)=w(U_i)e_i+A(U_i)$ and
$A(U_i)=\E\{\psi_i(\Gamma)\mid U_i\}$ almost surely.

\begin{lemma}[Integration by parts]\label{lem:ibp}
Under Assumption~\ref{ass:rate}(i), for almost every $u\in(0,1)$,
\begin{equation}\label{eq:ibp}
A(u)=w(u)\bar\tau(u)-\theta_w+\rho_w(u).
\end{equation}
\end{lemma}

\begin{proof}
Let $\tilde A$ be the right side of \eqref{eq:ibp}, and let $0<u_1<u_2<1$ be
continuity points of $\bar\tau$. By \eqref{eq:rank_term_centered},
$A(u_2)-A(u_1)=\int_{(u_1,u_2]}w\,d\bar\tau$. Integration by parts on
$[u_1,u_2]$, where $w$ is continuously differentiable and $\bar\tau$ has
bounded variation, together with
$\rho_w(u_2)-\rho_w(u_1)=-\int_{u_1}^{u_2}w'(v)\bar\tau(v)\,dv$ from
\eqref{eq:rank_term}, shows that $\tilde A(u_2)-\tilde A(u_1)$ equals the same
integral. Hence $A-\tilde A$ is constant on the continuity points of
$\bar\tau$, whose complement is countable. The constant is zero because
$A(U_i)$ and $\tilde A(U_i)$ both have mean zero: the first by equation (26) of
\citet{ShorackWe09}, the second because
$\E\{w(U_i)\bar\tau(U_i)\}=\theta_w$ and $\E\{\rho_w(U_i)\}=0$ by Fubini's
theorem, which applies because
$\int_0^1|w'(v)\bar\tau(v)|\,2v(1-v)\,dv<\infty$.
\end{proof}

\begin{proof}[Proof of Lemma~\ref{lem:oracle_rate}]
Define the $L$-statistic $L_n=n^{-1}\sum_{j=1}^nw(j/n)\,\bar\tau(U_{(j)})$.
Adding and subtracting $L_n$ and the population-weight residual sum gives
\begin{align}
\sqrt n(\widehat\theta_w^{\Gamma}-\theta_w)
&=\frac1{\sqrt n}\sum_{i=1}^nw(U_i)e_i
+\sqrt n(L_n-\theta_w)+R_{n,g}+R_{n,e},
\label{eq:oracle_decomp}\\
R_{n,g}
&=\frac1{\sqrt n}\sum_{j=1}^n
\{w_n(j/n)-w(j/n)\}\bar\tau(U_{(j)}),
\qquad
R_{n,e}
=\frac1{\sqrt n}\sum_{i=1}^n
\{w_{n,i}-w(U_i)\}e_i.\nonumber
\end{align}

\emph{The $L$-statistic.}
In the notation of \citet[Section~19.1]{ShorackWe09}, $L_n$ is the
$L$-statistic of the uniform observations $U_1,\ldots,U_n$ with $g=h=\bar\tau$,
weight function $w$ (their $J$), and constants $c_{nj}=w(j/n)$; its centering
is $\int_0^1wg\,dt=\theta_w$. Their Assumptions~1 and~2$'$ (pp.~662--664)
follow from the growth and derivative bounds of
Assumption~\ref{ass:rate}(i) and $b+\delta<1/2$, with $h_1=\bar\tau_+$ and
$h_2=\bar\tau_-$, which are left continuous by our convention, apart from two
points that we check directly. First, the step function equal to $c_{nj}$
on $((j-1)/n,j/n]$ is bounded by $2^bM\{t(1-t)\}^{-b}$ on every cell but the
last, where it equals the finite value $w(1)$, so their Assumption~1 holds with
$M$ replaced by $\max\{2^bM,|w(1)|\}$. Second, their equation~(31) holds because
$c_{nj}=w(t)$ at $t=j/n$. Their Theorem~1(ii) (p.~664, equation~(34)) then
gives
\[
\sqrt n(L_n-\theta_w)
=-\int_0^1w(t)\,\mathbb U_n(t)\,dg(t)+\op(1),
\qquad
\mathbb U_n(t)=\frac1{\sqrt n}\sum_{i=1}^n\{\ind(U_i\le t)-t\},
\]
and the integral equals $n^{-1/2}\sum_{i=1}^nA(U_i)$ by
\eqref{eq:rank_term_centered}, because $\ind(U_i\le t)$ and $\ind(U_i<t)$
differ only on a $d\bar\tau$-null set almost surely.

\emph{Finite-grid remainder.} The growth bound on $\bar\tau$ and $r\delta<1$
give $\E|\bar\tau(U_i)|^r<\infty$. With $r'=r/(r-1)$, H\"older's inequality
and \eqref{eq:rate_grid_diff_main} give
\[
|R_{n,g}|
\le\frac1{\sqrt n}
\left(\sum_{j=1}^n|w_n(j/n)-w(j/n)|^{r'}\right)^{1/r'}
\left(\sum_{i=1}^n|\bar\tau(U_i)|^r\right)^{1/r}
=\Op(n^{1/r-1/2})=\op(1),
\]
because $r>2$.

\emph{Random-rank remainder.} Conditional on $U_1,\ldots,U_n$, the weights
$w_{n,i}$ are fixed and the residuals $e_i$ are independent with mean zero,
since $\E(e_i\mid U_i)=\E[\E\{\Gamma_i-\tau(X_i)\mid X_i\}+\tau(X_i)-\bar\tau(U_i)\mid U_i]=0$.
Hence
\[
\Var(R_{n,e}\mid U_1,\ldots,U_n)
=\frac1n\sum_{i=1}^n\{w_{n,i}-w(U_i)\}^2\sigma_e^2(U_i),
\]
whose expectation tends to zero by \eqref{eq:rate_weight_residual_main}.
Chebyshev's inequality gives $R_{n,e}=\op(1)$.

\emph{Conclusion.} Substituting into \eqref{eq:oracle_decomp} and applying
Lemma~\ref{lem:ibp},
\[
\sqrt n(\widehat\theta_w^{\Gamma}-\theta_w)
=\frac1{\sqrt n}\sum_{i=1}^n\{w(U_i)e_i+A(U_i)\}+\op(1)
=\frac1{\sqrt n}\sum_{i=1}^n\psi_i(\Gamma)+\op(1),
\]
because $w(U_i)e_i+w(U_i)\bar\tau(U_i)=w(U_i)\Gamma_i$. The two parts of
$\psi_i(\Gamma)$ have mean zero, and
$\Var\{\psi_i(\Gamma)\}\le2\E\{w(U_i)^2e_i^2\}+2\Var\{A(U_i)\}<\infty$ by
Assumption~\ref{ass:rate}(iii) and equation (27) of \citet{ShorackWe09}. The
central limit theorem for i.i.d.\ summands gives the Gaussian limit.
\end{proof}

\paragraph{General rank weights.}
Appendices~\ref{app:proofs_dipw}--\ref{app:proof_halfsample} also use the
following conditions, in which
$\|w_n\|_{P_n,q}=(n^{-1}\sum_i|w_{n,i}|^q)^{1/q}$, with the empirical maximum
when $q=\infty$.

\begin{assumption}[Further conditions on the rank weight]\label{ass:weights}
For some $s,q\in[2,\infty]$ with $1/s+1/q\le1/2$:
\begin{enumerate}[label=(\alph*)]
\item $\|w_n\|_{P_n,q}=O_p(1)$;
\item $\E\{w(U_i)^4\}<\infty$;
\item the sample rank weights approximate the squared population weights:
\begin{equation}\label{eq:squared_weight_approx}
\frac1n\sum_{i=1}^n\{w_{n,i}^2-w(U_i)^2\}^2=o_p(1).
\end{equation}
\end{enumerate}
\end{assumption}

Apart from $w(U)\ne0$ almost surely, which holds for QINI and AUTOC,
Assumptions~\ref{ass:rate} and~\ref{ass:weights} are all that the proofs use
about the rank weight and its sample rank weights $w_n$:
Assumption~\ref{ass:rate} for each score to which Lemma~\ref{lem:oracle_rate} is
applied, including the limiting scores $\Gamma^0_{\mathrm{DIPW}}$ and
$\Gamma^0_\eta$ of Section~\ref{sec:theory}, and Assumption~\ref{ass:weights}
with $q$ paired with the exponent $s$ of Assumption~\ref{ass:nuisance}.
Under Assumption~\ref{ass:profile}, the QINI and AUTOC weights satisfy
Assumption~\ref{ass:rate}(i), Assumption~\ref{ass:rate} for every score
satisfying \eqref{eq:score_condition} with $\E(\Gamma_i^4)<\infty$, and
Assumption~\ref{ass:weights} with $q=\infty$ and any $s\in[2,\infty]$ for QINI
and with $q=2s/(s-2)$ and any $s\in(2,\infty]$ for AUTOC. The proofs use these facts without further comment. For any other
rank weight with $w(U)\ne0$ almost surely that satisfies
Assumptions~\ref{ass:rate} and~\ref{ass:weights} in this way, the results of
Sections~\ref{sec:dipw}--\ref{sec:several} hold.

\section{The Efficiency Bound and Denoised IPW (Sections~\ref{sec:dipw} and~\ref{sec:several})}\label{app:proofs_dipw}

This appendix proves the remaining results of Section~\ref{sec:dipw} and
Proposition~\ref{prop:several}. By the form of the influence function in
Lemma~\ref{lem:oracle_rate}, the influence functions of $\Gamma(B)$ and
$\Gamma(B^*)$ differ by $\chi_B=w(U)W\{B^*(X)-B(X)\}$. Because
$\E(W\mid X)=0$ and $\chi_B$ depends only on $(T,X)$, $\chi_B$ is orthogonal to
the tangent space, which contains $\psi\{\Gamma(B^*)\}$; the variance identity
is therefore Pythagoras' theorem. Moreover, because $\E\{W^2(Y-B^*)\mid X\}=0$
(Lemma~\ref{lem:moments}(a)), the objective of the DIPW regression equals $\wnorm{\gamma'H-B^*}^2$ up to a constant, so the regression is a projection. The
main new calculation is the pathwise derivative of $\theta_w(S)$, which brings the rank term into the efficient influence function.

\begin{lemma}[Moments and Gram matrices]\label{lem:moments}
Suppose Assumptions~\ref{assum:unconf} and~\ref{assum:overlap} hold,
$\E(Y_i^4)<\infty$, and $\E\{w(U)^4\}<\infty$. Let $H=(1,B_1,\ldots,B_d)'$ with
$d\ge0$ and $\wnorm{B_j}<\infty$ for each $j$, and let
$G_H=\E\{w(U_i)^2W_i^2H(X_i)H(X_i)'\}$.
\begin{enumerate}[label=(\alph*)]
\item $\E(W_i^2\mid X_i)=1/[p(X_i)\{1-p(X_i)\}]$ and
$\E(W_i^2Y_i\mid X_i)=B^*(X_i)/[p(X_i)\{1-p(X_i)\}]$, so
$\E[W_i^2\{Y_i-B^*(X_i)\}\mid X_i]=0$. Moreover,
$G_H=\E\{\rw(X_i)H(X_i)H(X_i)'\}$ and $\gamma'G_H\gamma=\wnorm{\gamma'H}^2$.
\item $\wnorm{B^*}$ and $\E\{w(U_i)^2(Y_i^\dagger)^2\}$ are finite, and so is
$\E\{w(U_i)^2\Gamma_i(B)^2\}$ for every $B$ with $\wnorm{B}<\infty$. The
variables $B^*(X_i)$, $Y_i^\dagger$, and $\Gamma_i(B^*)$ have finite fourth moments, and so
does $W_i\{Y_i-\gamma'H(X_i)\}$ for every $\gamma$ if
$\E\|H(X_i)\|^4<\infty$.
\item $G_H$ is positive definite if and only if $\wnorm{\gamma'H}>0$ for every
$\gamma\ne0$. When $w(U)\ne0$ almost surely, as for QINI and AUTOC, the
condition is that $\gamma'H=0$ almost surely only for $\gamma=0$, that is, that
no $B_j$ is almost surely constant or an affine function of the others; for
$H=(1,B)'$, it is that $B$ is not almost surely constant. If $G_H$ is positive
definite and $\Omega$ is a fixed matrix of full row rank, then
$G_{\Omega H}=\Omega G_H\Omega'$ is positive definite. Examples are the
subvector $(1,B_j)'$ and the reparametrization $(1,a+cB)'$ with $c\ne0$.
\end{enumerate}
\end{lemma}

\begin{proof}
Given $X_i$, $W_i$ equals $1/p$ with probability $p=p(X_i)$ and $-1/(1-p)$
otherwise; with Assumption~\ref{assum:unconf} this gives part (a), because
$U_i$ is a function of $X_i$.

For part (b), overlap gives $|W_i|\le1/\xi$. Hence
$\E\{w(U_i)^2(Y_i^\dagger)^2\}\le\xi^{-2}\E\{w(U_i)^2Y_i^2\}$, which is finite
by the Cauchy--Schwarz inequality, because $\E\{w(U)^4\}$ and $\E(Y_i^4)$ are
finite. By part (a), $B^*(X_i)=\E(W_i^2Y_i\mid X_i)/\E(W_i^2\mid X_i)$, so the
conditional Cauchy--Schwarz inequality gives
$\E(W_i^2\mid X_i)B^*(X_i)^2\le\E(W_i^2Y_i^2\mid X_i)$, and part (a) then gives
$\wnorm{B^*}^2\le\E\{w(U_i)^2(Y_i^\dagger)^2\}<\infty$. For every $B$ with
$\wnorm{B}<\infty$, $\Gamma_i(B)^2\le2(Y_i^\dagger)^2+2W_i^2B(X_i)^2$ and
$\E\{w(U_i)^2W_i^2B(X_i)^2\}=\wnorm{B}^2$ by part (a), so
$\E\{w(U_i)^2\Gamma_i(B)^2\}<\infty$. For the fourth moments,
$\E\{\mu_t(X_i)^4\}\le\E(Y_i^4)/\xi$ for $t=0,1$ by Jensen's inequality and
overlap, and $B^*=(1-p)\mu_1+p\mu_0$ is a convex combination of $\mu_1$ and
$\mu_0$, so $\E\{B^*(X_i)^4\}<\infty$. The bound $|W_i|\le1/\xi$ then gives
finite fourth moments for $Y_i^\dagger=W_iY_i$, for $\Gamma_i(B^*)$, and, if
$\E\|H(X_i)\|^4<\infty$, for $W_i\{Y_i-\gamma'H(X_i)\}$.

Part (c) follows from part (a): when $w(U)\ne0$ almost surely, $\wnorm{f}=0$
forces $f=0$ almost surely, and $\Omega'\gamma\ne0$ for $\gamma\ne0$ when
$\Omega$ has full row rank.
\end{proof}

\begin{proof}[Proof of Proposition~\ref{prop:variance_decomp}]
In \eqref{eq:psi_residual}, $\psi_i(\tau)$ is a function of $X_i$, and
$w(U_i)\{\Gamma_i-\tau(X_i)\}$ has conditional mean zero given $X_i$ by
\eqref{eq:score_condition}. Both terms are square integrable, as shown below,
so they are uncorrelated and their variances add:
\[
V(\Gamma)=V(\tau)+\E\{w(U_i)^2\Var(\Gamma_i\mid X_i)\},
\]
which is \eqref{eq:variance_decomp} with $C_w=V(\tau)$.

Both variances are finite. The second is at most
$\E\{w(U_i)^2\Gamma_i^2\}$. For the first, Lemma~\ref{lem:ibp} gives
$\psi_i(\tau)=A(U_i)+w(U_i)\{\tau(X_i)-\bar\tau(U_i)\}$, where
$\Var\{A(U_i)\}<\infty$ (Appendix~\ref{app:oracle}) and
$\E[w(U_i)^2\{\tau(X_i)-\bar\tau(U_i)\}^2]\le\E\{w(U_i)^2\tau(X_i)^2\}
\le\E\{w(U_i)^2\Gamma_i^2\}<\infty$, the second inequality by Jensen's
inequality conditional on $X_i$.

Finally, if $\E(\Gamma_i^4)<\infty$, then $\E\{\tau(X_i)^4\}\le\E(\Gamma_i^4)$
by Jensen's inequality, so Lemma~\ref{lem:oracle_rate} applies to the score
$\tau(X_i)$, which satisfies \eqref{eq:score_condition}, and $V(\tau)$ is the
asymptotic variance of the estimator with these scores.
\end{proof}

Section~\ref{subsec:adjusted} notes that every adjusted IPW score satisfies \eqref{eq:score_condition}, because $\E(W_i\mid X_i)=0$. The next lemma shows the converse: no other score that is affine in $Y_i$ satisfies \eqref{eq:score_condition} for every distribution of the potential outcomes.

\begin{lemma}[Affine scores are adjusted IPW scores]\label{lem:class}
Suppose Assumptions~\ref{assum:unconf}--\ref{assum:overlap} hold. Let $\Gamma_i=a(T_i,X_i)Y_i+c(T_i,X_i)$, where the measurable functions $a$ and $c$ do not depend on the distribution of the potential outcomes. If $\E(\Gamma_i\mid X_i)=\tau(X_i)$ for every conditional distribution of the potential outcomes given $X_i$ with bounded conditional means, then $\Gamma_i=W_i\{Y_i-B(X_i)\}$ almost surely, with $B(x)=\{1-p(x)\}c(0,x)$.
\end{lemma}

\begin{proof}
Write $a_t=a(t,X_i)$ and $c_t=c(t,X_i)$, and $p=p(X_i)$. Under
Assumption~\ref{assum:unconf},
$\E(\Gamma_i\mid X_i)=pa_1\mu_1(X_i)+(1-p)a_0\mu_0(X_i)+pc_1+(1-p)c_0$.
This equals $\mu_1(X_i)-\mu_0(X_i)$ for all bounded $(\mu_1,\mu_0)$ if and
only if $pc_1+(1-p)c_0=0$ (take $\mu_1=\mu_0=0$), $pa_1=1$ (vary $\mu_1$),
and $(1-p)a_0=-1$ (vary $\mu_0$). The last two conditions say
$a(T_i,X_i)=T_i/p-(1-T_i)/(1-p)=W_i$. The first says
$c(T_i,X_i)=-\lambda(X_i)(T_i-p)$ with $\lambda=c_0/p$, so that
$\Gamma_i=W_i\{Y_i-B(X_i)\}$ with $B=p(1-p)\lambda=(1-p)c_0$.
\end{proof}

\begin{proof}[Proof of Theorem~\ref{thm:efficiency}]
\emph{Model and tangent space.} The model with known propensity fixes the
conditional law of $T$ given $X$ and leaves the law of $X$ and the conditional
law of $Y$ given $(T,X)$ unrestricted, apart from the continuity of $F_S$
assumed in Section~\ref{subsec:setup}. We compute the bound at
a distribution $P$ in this model that satisfies Assumption~\ref{ass:profile}
and $\E(Y^4)<\infty$. The tangent space $\dot{\mathcal P}$ at $P$
\citep{hahn1998role} consists of the
square-integrable sums $\ell=\ell_X+\ell_Y$ of a mean-zero function $\ell_X$ of
$X$ and a function $\ell_Y$ of $(Y,T,X)$ with $\E(\ell_Y\mid T,X)=0$. The two
subspaces are orthogonal in $L_2(P)$, and every bounded $\ell\in\dot{\mathcal P}$
is the score of the submodel $dP_\varepsilon=(1+\varepsilon\ell)\,dP$.

\emph{Pathwise derivative.} Fix a bounded $\ell=\ell_X+\ell_Y\in\dot{\mathcal P}$
and its submodel. Along the submodel, the target changes through three channels: the covariate law over which it averages, the conditional average treatment effect, and the priority quantiles, which depend on the covariate law. Under $P_\varepsilon$
the covariate law is $(1+\varepsilon\ell_X)\,dP_X$, the propensity is
unchanged because $\E(\ell_Y\mid T,X)=0$, and the conditional law of $Y$ given
$(T,X)$ has density ratio $1+\varepsilon\ell_Y/(1+\varepsilon\ell_X)$. Hence
$\mu_{t,\varepsilon}(x)=\mu_t(x)+\varepsilon\,\E\{Y\ell_Y\mid T=t,X=x\}/\{1+\varepsilon\ell_X(x)\}$
and
\[
\frac{\partial}{\partial\varepsilon}\tau_\varepsilon(x)\Big|_{\varepsilon=0}
=\E[W\{Y-\mu_T(X)\}\ell_Y\mid X=x],
\]
where $Y$ may be centered at $\mu_T(X)$ because $\E(\ell_Y\mid T,X)=0$. The
distribution function of the rule's value is
$F_{S,\varepsilon}(q)=F_S(q)+\varepsilon\,\E\{\ind(S(X)\le q)\ell_X(X)\}$, so
the priority quantile of a point $x$ is
$U_\varepsilon(x)=U(x)-\varepsilon\,\kappa(x)$ with
$\kappa(x)=\E\{\ind(S(X')\le S(x))\ell_X(X')\}$ for $X'\sim P_X$. Because
$\E\{\ell_X(X')\}=0$, also $\kappa(x)=-\E\{\ind(S(X')>S(x))\ell_X(X')\}$,
whence
\begin{equation}\label{eq:c_bound}
|\kappa(x)|\le\|\ell_X\|_\infty\min\{U(x),1-U(x)\},
\qquad
\kappa(x)=-\E\big[\{\ind(U(X')<U(x))-U(x)\}\ell_X(X')\big].
\end{equation}

\emph{Differentiation under the expectation.} The target is
$\theta_w(P_\varepsilon)=\E[(1+\varepsilon\ell_X)\,w(U_\varepsilon(X))\,\tau_\varepsilon(X)]$.
By \eqref{eq:c_bound}, for $\varepsilon\|\ell_X\|_\infty\le1/2$ the point
$U_\varepsilon(x)$ lies in $[U(x)/2,\,U(x)+\{1-U(x)\}/2]$, so the mean value
theorem and the derivative bound in Assumption~\ref{ass:rate}(i) give
$|w(U_\varepsilon(x))-w(U(x))|\le\varepsilon|\kappa(x)|\,C\{U(x)(1-U(x))\}^{-b-1}
\le\varepsilon C\{U(x)(1-U(x))\}^{-b}$. Writing
$\bar m(x)=\E(|Y|\mid T=1,X=x)+\E(|Y|\mid T=0,X=x)$, the difference quotient
of the integrand is therefore dominated, for such $\varepsilon$, by
\[
C\{U(X)(1-U(X))\}^{-b}\{|\tau(X)|+\bar m(X)\}
+C|w(U(X))|\{|\tau(X)|+\bar m(X)\},
\]
which is integrable by the Cauchy--Schwarz inequality because $2b<1$,
$\E\{w(U)^2\}<\infty$, and $\E\{\tau(X)^2+\bar m(X)^2\}\le C\E(Y^2)<\infty$
under overlap. Dominated convergence therefore justifies differentiation
under the expectation, and collecting the three derivatives,
\begin{align*}
\frac{\partial}{\partial\varepsilon}\theta_w(P_\varepsilon)\Big|_{\varepsilon=0}
&=\E\{w(U)\tau(X)\ell_X(X)\}
+\E[w(U)W\{Y-\mu_T(X)\}\ell_Y]
-\E\{w'(U)\tau(X)\kappa(X)\}.
\end{align*}

\emph{The rank term.} For the third term, insert the second expression in \eqref{eq:c_bound},
condition on $U$ in the inner expectation, and apply Fubini's theorem:
\[
-\E\{w'(U)\tau(X)\kappa(X)\}
=\E\Big[\ell_X(X')\int_0^1w'(v)\bar\tau(v)\{\ind(U(X')<v)-v\}\,dv\Big]
=\E\{\rho_w(U)\ell_X(X)\}.
\]
The interchange is justified because, integrating first over the law of
$U(X')$, $\int_0^1|\ind(u<v)-v|\,du=2v(1-v)$, so the double integral of the
absolute integrand is at most
$2\|\ell_X\|_\infty\,\E[\{U(1-U)\}\,|w'(U)|\,|\tau(X)|]
\le C\,\E[\{U(1-U)\}^{-b}|\tau(X)|]<\infty$
by the Cauchy--Schwarz inequality, $2b<1$, and $\E\{\tau(X)^2\}<\infty$.
Since $\E[\{w(U)\tau(X)-\theta_w+\rho_w(U)\}\ell_Y]=0$ and
$\E[w(U)W\{Y-\mu_T(X)\}\ell_X]=0$ by iterated expectations, the derivative
equals $\E(\psi^*\ell)$ with
\[
\psi^*=w(U)\tau(X)-\theta_w+\rho_w(U)+w(U)W\{Y-\mu_T(X)\}
=w(U)\Gamma(B^*)-\theta_w+\rho_w(U)=\psi\{\Gamma(B^*)\},
\]
because $\Gamma(B^*)=\tau(X)+W\{Y-\mu_T(X)\}$. Thus $\theta_w$ is pathwise
differentiable relative to the tangent space with gradient $\psi^*$.

\emph{Efficiency.} The first three terms of $\psi^*$ form a mean-zero
function of $X$, and the last has conditional mean zero given $(T,X)$; both are
square integrable because $\psi^*=\psi\{\Gamma(B^*)\}$ is, by
Lemma~\ref{lem:oracle_rate} and Lemma~\ref{lem:moments}(b). Hence
$\psi^*\in\dot{\mathcal P}$. A gradient that lies in the closed linear span
of the tangent set is the efficient influence function
\citep[Section~25.3]{vandervaart1998}, and its variance $\Veff$ is the
semiparametric efficiency bound by the convolution theorem
\citep[Theorem~25.20]{vandervaart1998}. Since $\Var\{\Gamma(B^*)\mid X\}=\E[W^2\{Y-\mu_T(X)\}^2\mid X]=\sigma_1^2(X)/p(X)+\sigma_0^2(X)/\{1-p(X)\}$, Proposition~\ref{prop:variance_decomp} gives the expression for $\Veff$ displayed after Theorem~\ref{thm:efficiency}.

\emph{Unknown propensity.} If the propensity is unrestricted, scores gain
a component $\ell_T=\varphi(X)\{T-p(X)\}$ with $\varphi$ bounded, and the
tangent space becomes the closed linear span of $\dot{\mathcal P}$ and these
components. The target does not depend on the propensity, so the derivative
along $\ell_T$ is zero. The part $w(U)\tau(X)-\theta_w+\rho_w(U)$ of $\psi^*$
is a function of $X$ and is orthogonal to $\ell_T$ because
$\E\{T-p(X)\mid X\}=0$, so
$\E(\psi^*\ell_T)=\E[\varphi(X)\{T-p(X)\}w(U)W\{Y-\mu_T(X)\}]=0$ by
conditioning on $(T,X)$. Hence $\psi^*$ remains a gradient, lies in the
enlarged tangent space, and is still the efficient influence function.

\emph{Part (ii).} Let $\wnorm{B}<\infty$. Then
$\E\{w(U)^2\Gamma(B)^2\}<\infty$ by Lemma~\ref{lem:moments}(b), so
$V\{\Gamma(B)\}$ is defined, and $\Gamma(B)-\Gamma(B^*)=W\{B^*(X)-B(X)\}$,
which gives \eqref{eq:orthogonal_decomp}. The difference
$\chi_B=w(U)W\{B^*(X)-B(X)\}$ satisfies
$\E(\chi_B\ell_X)=\E[w(U)\{B^*(X)-B(X)\}\ell_X(X)\E(W\mid X)]=0$ and
$\E(\chi_B\ell_Y)=\E[w(U)W\{B^*(X)-B(X)\}\E(\ell_Y\mid T,X)]=0$, so
$\chi_B\perp\dot{\mathcal P}$. Since $\psi^*\in\dot{\mathcal P}$, also
$\E(\psi^*\chi_B)=0$, so
$V\{\Gamma(B)\}=\Veff+\E(\chi_B^2)=\Veff+\wnorm{B-B^*}^2$, the last equality
by Lemma~\ref{lem:moments}(a); this is \eqref{eq:distance_identity}. Hence
$B^*$ minimizes $V\{\Gamma(B)\}$.
\end{proof}

\begin{proof}[Proof of Proposition~\ref{prop:aipw_ipw}]
Applying \eqref{eq:distance_identity} to $B$ and to $0$ gives $V(Y^\dagger)-V\{\Gamma(B)\}=\wnorm{B^*}^2-\wnorm{B-B^*}^2$.
\end{proof}

\begin{proof}[Proof of Proposition~\ref{prop:several}]
Write $Y_i-\gamma'H(X_i)=\{Y_i-B^*(X_i)\}+\{B^*(X_i)-\gamma'H(X_i)\}$ and
expand the square in the regression objective
$\E[w(U_i)^2W_i^2\{Y_i-\gamma'H(X_i)\}^2]$. By Lemma~\ref{lem:moments}(a), the
cross term vanishes and the last term equals $\wnorm{\gamma'H-B^*}^2$, so
\eqref{eq:feasibility} holds with $\gamma'H$ in place of $a+cB$. All terms are
finite, and so are $G_H$ and $\mathsf m_H=\E\{w(U_i)^2W_i^2H(X_i)Y_i\}$, by the
Cauchy--Schwarz inequality and Lemma~\ref{lem:moments}(a) and~(b), because
$\wnorm1^2\le\E\{w(U)^2\}/\{\xi(1-\xi)\}$ and $\wnorm{B_j}<\infty$ for
each $j$. The first term on the right of
\eqref{eq:feasibility} does not involve $\gamma$, so $\gamma_H$ minimizes
$\wnorm{\gamma'H-B^*}$ over $\gamma\in\R^{d+1}$; positive definiteness of
$G_H$ makes the minimizer unique, $\gamma_H=G_H^{-1}\mathsf m_H$, and
$\gamma_H'H=\proj B^*$ is the orthogonal projection of $B^*$ onto
$\operatorname{span}(H)$ in the inner product $\langle f,g\rangle_w=\E(\rw fg)$.
This proves the second equality in \eqref{eq:several_dipw}, and hence in \eqref{eq:oracle_dipw}.

For $f\in\operatorname{span}(H)$, $f-\proj B^*$ lies in
$\operatorname{span}(H)$ and $\proj B^*-B^*$ is orthogonal to it, so
\[
\wnorm{f-B^*}^2=\wnorm{f-\proj B^*}^2+\wnorm{\proj B^*-B^*}^2 .
\]
The variance identity \eqref{eq:distance_identity}, applied to $f$ and to
$\proj B^*$, turns this into
$V\{\Gamma(f)\}-V(\Gamma_H)=\wnorm{f-\proj B^*}^2$, with
$V(\Gamma_H)=V\{\Gamma(B^*)\}+\wnorm{B^*-\proj B^*}^2$; taking $f=\gamma'H$
gives the first statement of part (i).
The projection depends on $H$ only through $\operatorname{span}(H)$, so the
DIPW score is invariant to reparametrizations of $H$. Moreover,
$V(\Gamma_H)=\Veff$ exactly when $\wnorm{B^*-\proj B^*}=0$. For QINI and AUTOC,
$w(U)\ne0$ almost surely, so this says that $B^*=\proj B^*$ almost surely, that
is, $B^*=\gamma'H$ almost surely for some $\gamma$. Then
$\Gamma(\proj B^*)=\Gamma(B^*)$ almost surely, so the two influence functions
coincide. This proves part (ii).
If $\tilde H$ satisfies the same conditions as $H$ and
$\operatorname{span}(\tilde H)\subseteq\operatorname{span}(H)$, then
$\Pi_{\tilde H}B^*\in\operatorname{span}(H)$, so the
comparison with $f=\Pi_{\tilde H}B^*$ gives
$V\{\Gamma(\Pi_{\tilde H}B^*)\}-V(\Gamma_H)=\wnorm{\Pi_{\tilde H}B^*-\proj B^*}^2\ge0$,
and $\Gamma(\Pi_{\tilde H}B^*)=\Gamma_{\tilde H}$. Taking
$\tilde H=(1,B_j)'$ gives the first inequality in part (i), and the first
statement of part (i) for $\tilde H=(1,B_j)'$, with $\gamma=0$ and
$\gamma=(0,1)'$, gives the second.
\end{proof}

\begin{proof}[Proof of Proposition~\ref{prop:oracle_projection}]
It is Proposition~\ref{prop:several} with $H=(1,B)'$, for which $G_H$ is positive definite by Lemma~\ref{lem:moments}(c) because $B$ is not almost surely constant, $\gamma_H=(a_B,c_B)'$, and $\gamma'H=a+cB$ for $\gamma=(a,c)'$. Part (i) combines the formula for $V(\Gamma_H)$ in Proposition~\ref{prop:several}(i) with Proposition~\ref{prop:several}(ii), and part (ii) is the comparison in Proposition~\ref{prop:several}(i). Part (iii) holds because the DIPW score \eqref{eq:several_dipw} depends on $H$
only through $\operatorname{span}(H)$ and $\operatorname{span}(1,a+cB)=\operatorname{span}(1,B)$ for $c\ne0$.
\end{proof}

\paragraph{Relation to \citet{lin2013agnostic}.}
\citet{lin2013agnostic} studies the average treatment effect under a constant propensity, so take $w\equiv1$, $H=(1,X')'$, and $p(X)\equiv p$. The variance weight $\rw=1/\{p(1-p)\}$ is then constant, so
$\proj B^*=(1-p)\Pi\mu_1+p\Pi\mu_0$, where $\Pi$ is the $L_2(P_X)$ projection
onto the affine functions of $X$. Write
$\Pi\mu_t=\alpha_t+\beta_t'(X-\E X)$; because $T$ is independent of $X$,
$(\alpha_t,\beta_t)$ are the population coefficients of the least-squares
regression of $Y$ on $(1,X-\E X)$ in arm $t$, the limits of the coefficients of
the interacted regression of \citet{lin2013agnostic}. Checking $T=1$ and $T=0$
separately gives
\[
W\{Y-\proj B^*(X)\}
=\frac{T}{p}\{Y-\Pi\mu_1(X)\}-\frac{1-T}{1-p}\{Y-\Pi\mu_0(X)\}+\Pi\mu_1(X)-\Pi\mu_0(X),
\]
which is the influence function of Lin's estimator plus the target, because
$\alpha_1-\alpha_0=\E\{\tau(X)\}$. Under i.i.d.\ sampling with Bernoulli
assignment, DIPW and Lin's estimator therefore have the same influence function
and are asymptotically equivalent by Theorem~\ref{thm:general}, which holds
for $w\equiv1$ by the extension to general rank weights at the end of
Appendix~\ref{app:oracle}.

\section{Asymptotic Normality of DIPW (Theorem~\ref{thm:main} and Corollary~\ref{cor:variance})}\label{app:proof_main}

This appendix proves Theorem~\ref{thm:main} and Corollary~\ref{cor:variance}
for a vector $H=(1,B_1,\ldots,B_d)'$ of any fixed number $d$ of denoisers,
which gives Theorem~\ref{thm:general}; Section~\ref{sec:theory} is the case
$d=1$. The feasible score differs from the limiting score by the IPW weight
times the errors of the fitted denoisers and of the estimated coefficients,
as in \eqref{eq:delta_decomp}. Given the covariates and the training information of
fold $k$, the IPW weights in fold $k$ are independent with mean zero, so a
rank-weighted sum of such terms has conditional second moment at most a
constant times the rank-weighted average of the squared errors
(Lemma~\ref{lem:wls_lln}(b)). Convergence, not a rate, therefore makes the
remainder negligible. The bound holds for every subsample drawn independently
of the data, which Appendix~\ref{app:proof_halfsample} uses for the
half-samples.

\begin{theorem}[Multiple denoisers]\label{thm:general}
Let $H=(1,B_1,\ldots,B_d)'$ with $d\ge0$, let the denoisers be cross-fitted as in
Section~\ref{subsec:dipwscoreestimation}, and let $\widehat\gamma\in\R^{d+1}$ solve
\eqref{eq:feasible_projection} with $\R^{d+1}$ in place of $\R^{2}$. Suppose the conditions of
Theorem~\ref{thm:main} hold, with Assumptions~\ref{ass:nuisance}
and~\ref{ass:projection} read for
$\widehat H_{-k}=(1,\widehat B_{1,-k},\ldots,\widehat B_{d,-k})'$ and
$H_0=(1,B_{0,1},\ldots,B_{0,d})'$, and let $\gamma_0=\gamma_{H_0}$. Then the
conclusions of Theorem~\ref{thm:main} hold, and so do those of
Corollary~\ref{cor:variance} for every $\eta\in\R^{d+1}$, with $B^*=\gamma'H_0$
almost surely for some $\gamma\in\R^{d+1}$ in place of $B^*=a+cB_0$ almost
surely. If also $V_{\mathrm{DIPW}}>0$, Corollary~\ref{cor:halfsample}
holds. Finally, DIPW with a subset of the fitted
denoisers, or with fixed affine combinations of them, has asymptotic variance
at least $V_{\mathrm{DIPW}}$.
\end{theorem}

\paragraph{Notation.}
Throughout this appendix, $H$, $\widehat H_{-k}$, $H_0$, and $\gamma_0$ are as
in Theorem~\ref{thm:general}, and $\eta\in\R^{d+1}$ is fixed. We use
Assumption~\ref{ass:weights} with the exponent $s$ of
Assumption~\ref{ass:nuisance}, and Assumption~\ref{ass:rate} for the scores
$\Gamma^0_{\mathrm{DIPW},i}$ and $\Gamma^0_{\eta,i}$. For the QINI and AUTOC
weights, both assumptions hold as noted at the end of
Appendix~\ref{app:oracle}: these scores satisfy \eqref{eq:score_condition} and
have finite fourth moments by Lemma~\ref{lem:moments}(b). Write
\[
Z_{0i}=W_iH_0(X_i),\qquad
G_0=\E\{w(U_i)^2Z_{0i}Z_{0i}'\},\qquad
\mathsf m_0=\E\{w(U_i)^2Z_{0i}Y_i^\dagger\}.
\]
Under Assumptions~\ref{assum:overlap} and~\ref{ass:projection},
$\wnorm{B_{0,j}}<\infty$ for each $j$, by the Cauchy--Schwarz inequality and
$\E\{w(U)^4\}<\infty$, and $G_0=G_{H_0}$ is positive definite, so the proof of
Proposition~\ref{prop:several} gives $\gamma_0=G_0^{-1}\mathsf m_0$ and
$\Gamma^0_{\mathrm{DIPW},i}=\Gamma_i(\Pi_{H_0}B^*)$. Let
$\Delta_i=\widehat H_i-H_0(X_i)$, whose first component is zero; then
\begin{equation}\label{eq:delta_decomp}
\widehat\Gamma_{\mathrm{DIPW},i}-\Gamma_{\mathrm{DIPW},i}^0
=-(\widehat\gamma-\gamma_0)'Z_{0i}-\widehat\gamma'W_i\Delta_i.
\end{equation}
The fold partition is drawn independently of the data. In the conditional
arguments below, we enlarge $\cT_k$ to include the fold partition and any
randomization used in training.

\begin{lemma}[Rank-weighted sums]\label{lem:wls_lln}
Suppose Assumptions~\ref{assum:overlap}, \ref{ass:projection},
and~\ref{ass:weights} hold.
\begin{enumerate}[label=(\alph*)]
\item For i.i.d.\ pairs $(U_i,\zeta_i)$ with $\E(\zeta_i^2)<\infty$,
\begin{equation}\label{eq:generic_wlln}
\frac1n\sum_{i=1}^nw_{n,i}^2\zeta_i
\xrightarrow p\E\{w(U_i)^2\zeta_i\}.
\end{equation}
In particular,
\begin{align}
\frac1n\sum_{i=1}^nw_{n,i}^2Z_{0i}Z_{0i}'&\xrightarrow p G_0,
\qquad
\frac1n\sum_{i=1}^nw_{n,i}^2Z_{0i}Y_i^\dagger\xrightarrow p \mathsf m_0,
\label{eq:wls_lln}\\
\frac1n\sum_{i=1}^nw_{n,i}^2
\{\|Z_{0i}\|^2+(Y_i^\dagger)^2\}&=\Op(1).
\label{eq:wls_moment_op}
\end{align}
If Assumption~\ref{ass:nuisance} also holds, with its exponent $s$ paired with
the $q$ of Assumption~\ref{ass:weights}, then
\begin{equation}\label{eq:emp_nuisance}
\frac1n\sum_{i=1}^nw_{n,i}^2(1+W_i^2)\|\Delta_i\|^2=\op(1).
\end{equation}
\item Let $J\subseteq\{1,\ldots,n\}$ be drawn independently of the data, the
folds, and the fitting randomization, with $n_J=|J|$, and let $w_{n_J,J,i}$ be
the sample rank weights recomputed within $J$, as in
Corollary~\ref{cor:halfsample}; for $J=\{1,\ldots,n\}$ they are the $w_{n,i}$.
For each fold $k$, let $f_i=f_{-k}(X_i)$ for $i\in I_k$, where $f_{-k}$
depends on the data at most through $\cT_k$. Then
\[
\E\Big[\Big\|\frac1{\sqrt{n_J}}\sum_{i\in J\cap I_k}w_{n_J,J,i}W_if_i\Big\|^2
\Bigm|\cT_k,X_1,\ldots,X_n,J\Big]
\le\frac1{\xi(1-\xi)}\,\frac1{n_J}\sum_{i\in J\cap I_k}w_{n_J,J,i}^2\|f_i\|^2 .
\]
Consequently, $n_J^{-1/2}\sum_{i\in J}w_{n_J,J,i}W_if_i$ is $\Op(1)$, or
$\op(1)$, whenever $n_J^{-1}\sum_{i\in J}w_{n_J,J,i}^2\|f_i\|^2$ is.
\end{enumerate}
\end{lemma}

\begin{proof}
(a) By the Cauchy--Schwarz inequality, \eqref{eq:squared_weight_approx}, and
$n^{-1}\sum_i\zeta_i^2=\Op(1)$, replacing $w_{n,i}^2$ by $w(U_i)^2$ changes the
average in \eqref{eq:generic_wlln} by $\op(1)$, and
$n^{-1}\sum_iw(U_i)^2\zeta_i\to_p\E\{w(U_i)^2\zeta_i\}$ by the law of large
numbers, the expectation being finite by the Cauchy--Schwarz inequality,
$\E\{w(U_i)^4\}<\infty$, and $\E(\zeta_i^2)<\infty$. This proves
\eqref{eq:generic_wlln}. Applying it
entrywise with $\zeta_i=Z_{0i}Z_{0i}'$, $\zeta_i=Z_{0i}Y_i^\dagger$,
$\zeta_i=\|Z_{0i}\|^2$, and $\zeta_i=(Y_i^\dagger)^2$ proves \eqref{eq:wls_lln}
and \eqref{eq:wls_moment_op}; the second moments of these $\zeta_i$ are finite
by overlap and the fourth moments in Assumption~\ref{ass:projection}.

For \eqref{eq:emp_nuisance}, since $|W_i|\le1/\xi$, H\"older's inequality with
exponents $q/2$ and $s/2$ gives
\[
\frac1n\sum_{i=1}^nw_{n,i}^2(1+W_i^2)\|\Delta_i\|^2
\le C\|w_n\|_{P_n,q}^2
\left(\frac1n\sum_{i=1}^n\|\Delta_i\|^{s}\right)^{2/s},
\]
with the empirical maximum when $s=\infty$; when $1/s+1/q<1/2$, the same bound
holds because empirical $L_p$ norms are nondecreasing in $p$. For finite $s$,
the covariates in fold $I_k$ are i.i.d.\ draws from $P_X$ independent of
$\cT_k$, so
\[
\E\left[\left.\frac1{|I_k|}\sum_{i\in I_k}\|\Delta_i\|^{s}
\right|\cT_k\right]
=\|\widehat H_{-k}-H_0\|_{P,s\mid\cT_k}^{s}=\op(1).
\]
Conditional Markov's inequality and the fixed number of folds give
$n^{-1}\sum_i\|\Delta_i\|^{s}=\op(1)$; when $s=\infty$ the conditional
essential-supremum bound gives the same conclusion directly. Together with
$\|w_n\|_{P_n,q}=O_p(1)$ this proves \eqref{eq:emp_nuisance}.

(b) Condition on $\cT_k$, $X_1,\ldots,X_n$, and $J$. The weights
$w_{n_J,J,i}$ depend only on $J$ and the covariates in $J$, and $f_i$ depends
only on $\cT_k$ and $X_i$, so both are fixed. The assignments in $I_k$ do not
enter $\cT_k$, and $J$ and the fold partition are independent of the data, so
the $W_i$ with $i\in J\cap I_k$ are still independent, with mean zero and
variance $1/[p(X_i)\{1-p(X_i)\}]\le1/\{\xi(1-\xi)\}$. The cross terms in the
squared sum therefore have conditional mean zero, which gives the
inequality. The second statement follows fold by fold from Lemma~6.1
of \citet{chernozhukov2018dml}, which turns conditional $\Op(1)$ and $\op(1)$
statements into unconditional ones, because the number of folds is fixed.
\end{proof}

\begin{proof}[Proof of Theorem~\ref{thm:main}]
\emph{Consistency of the coefficients.} Let $\widehat Z_i=W_i\widehat H_i$,
$\widehat G_n=n^{-1}\sum_iw_{n,i}^2\widehat Z_i\widehat Z_i'$, and
$\widehat{\mathsf m}_n=n^{-1}\sum_iw_{n,i}^2\widehat Z_iY_i^\dagger$. Since
$\widehat Z_i-Z_{0i}=W_i\Delta_i$, the Cauchy--Schwarz inequality bounds
$\|\widehat G_n-n^{-1}\sum_iw_{n,i}^2Z_{0i}Z_{0i}'\|$ and
$\|\widehat{\mathsf m}_n-n^{-1}\sum_iw_{n,i}^2Z_{0i}Y_i^\dagger\|$ by products
of square roots of the averages in \eqref{eq:wls_moment_op}
and~\eqref{eq:emp_nuisance}, plus the average in \eqref{eq:emp_nuisance}, so
both differences are $\op(1)$. Hence $\widehat G_n\to_pG_0$ and
$\widehat{\mathsf m}_n\to_p\mathsf m_0$ by \eqref{eq:wls_lln}; $\widehat G_n$
is invertible with probability tending to one because $G_0$ is positive
definite, and the solution $\widehat\gamma=\widehat G_n^{-1}\widehat{\mathsf
m}_n$ of \eqref{eq:feasible_projection} converges in probability to
$G_0^{-1}\mathsf m_0=\gamma_0$, which is \eqref{eq:gamma_consistency}.

\emph{Score remainder.} By \eqref{eq:delta_decomp}, the left side of
\eqref{eq:main_remainder} equals
$-(\widehat\gamma-\gamma_0)'\Lambda_1-\widehat\gamma'\Lambda_2$, where
$\Lambda_1=n^{-1/2}\sum_iw_{n,i}Z_{0i}$ and
$\Lambda_2=n^{-1/2}\sum_iw_{n,i}W_i\Delta_i$. Apply Lemma~\ref{lem:wls_lln}(b) with
$J=\{1,\ldots,n\}$ twice. With $f=H_0$, \eqref{eq:generic_wlln} gives
$\Lambda_1=\Op(1)$; with $f=\Delta$, \eqref{eq:emp_nuisance} gives
$\Lambda_2=\op(1)$. Since $\widehat\gamma-\gamma_0=\op(1)$ and
$\widehat\gamma=\Op(1)$, this proves \eqref{eq:main_remainder}.

\emph{Limit distribution.} The limiting score $\Gamma^0_{\mathrm{DIPW},i}$
satisfies \eqref{eq:score_condition} because $\E(W_i\mid X_i)=0$, and
Assumption~\ref{ass:rate} holds for it. Lemma~\ref{lem:oracle_rate} gives its
expansion, and \eqref{eq:main_remainder} with Slutsky's theorem transfers the
expansion to $\widehat\theta_{\mathrm{DIPW}}$, which is \eqref{eq:main_alr}.
The variance in \eqref{eq:main_clt} is
$V(\Gamma^0_{\mathrm{DIPW}})=\Veff+\wnorm{B^*-\Pi_{H_0}B^*}^2$ by
Proposition~\ref{prop:several}(i) with $H=H_0$.
\end{proof}

\begin{proof}[Proof of Corollary~\ref{cor:variance}]
If $B^*=\gamma'H_0$ almost surely for some $\gamma$, then
$\wnorm{B^*-\gamma'H_0}=0$, so $\gamma$ attains the minimum that defines
$\gamma_0$. The minimizer is unique because $G_0$ is positive definite, so
$\gamma_0=\gamma$ and $\Pi_{H_0}B^*=B^*$ almost surely. Hence
$V_{\mathrm{DIPW}}=\Veff$ by \eqref{eq:main_clt} and
$\Gamma^0_{\mathrm{DIPW},i}=\Gamma_i(B^*)$ almost surely, so by
\eqref{eq:main_remainder} DIPW is asymptotically equivalent to the RATE
estimator with the score $\Gamma(B^*)$ and the same empirical ranks.

For every $\eta$, the estimator $\widehat\theta_\eta$ differs from the estimator with the score
$\Gamma^0_{\eta,i}$ by $-\eta'\Lambda_2/\sqrt n$, and $\Lambda_2=\op(1)$ by the
proof of Theorem~\ref{thm:main}, so Lemma~\ref{lem:oracle_rate} and Slutsky's
theorem give the expansion of $\widehat\theta_\eta$ with influence function
$\psi_i(\Gamma^0_\eta)$. Since $\eta'H_0\in\operatorname{span}(H_0)$,
Proposition~\ref{prop:several}(i) with $H=H_0$ and $\gamma=\eta$ gives
$V_\eta-V_{\mathrm{DIPW}}=\wnorm{\eta'H_0-\Pi_{H_0}B^*}^2$. Taking $\eta=0$
gives the IPW comparison, and $\eta=\iota_j$, the $(j+1)$th unit vector of
$\R^{d+1}$, the comparison with AIPW with the $j$th denoiser. If
$\widehat\eta\to_p\bar\eta$, then
$\sqrt n(\widehat\theta_{\widehat\eta}-\widehat\theta_{\bar\eta})
=-(\widehat\eta-\bar\eta)'(\Lambda_1+\Lambda_2)=\op(1)$, because
$\Lambda_1=\Op(1)$ and $\Lambda_2=\op(1)$ by the proof of
Theorem~\ref{thm:main}.
\end{proof}

\begin{proof}[Proof of Theorem~\ref{thm:general}]
The proofs of Theorem~\ref{thm:main} and Corollary~\ref{cor:variance} above,
and that of Corollary~\ref{cor:halfsample} in
Appendix~\ref{app:proof_halfsample}, are written for this $H$. For the last
statement, let $\Omega$ be a fixed matrix of full row rank with first row
$(1,0,\ldots,0)$. The fitted denoisers $\Omega\widehat H_{-k}$ satisfy
Assumptions~\ref{ass:nuisance} and~\ref{ass:projection} with limit
$\tilde H_0=\Omega H_0$, because
$\|\Omega(\widehat H_{-k}-H_0)\|\le\|\Omega\|\,\|\widehat H_{-k}-H_0\|$ and
$G_{\Omega H_0}=\Omega G_{H_0}\Omega'$ is positive definite by
Lemma~\ref{lem:moments}(c). Applied to $\Omega\widehat H_{-k}$, the
conclusions of Theorem~\ref{thm:main} give DIPW built from it the asymptotic
variance $V\{\Gamma(\Pi_{\tilde H_0}B^*)\}$, which is at least
$V_{\mathrm{DIPW}}$ by
Proposition~\ref{prop:several}(i) with $H=H_0$, because
$\Pi_{\tilde H_0}B^*\in\operatorname{span}(\tilde H_0)\subseteq\operatorname{span}(H_0)$. Selecting
rows gives DIPW with any subset of the fitted denoisers, and a matrix whose
rows after the first are fixed affine combinations gives DIPW with those
combinations.
\end{proof}

\section{Half-Sample Inference (Corollary~\ref{cor:halfsample})}\label{app:proof_halfsample}

This appendix proves Corollary~\ref{cor:halfsample}. The proof has three steps. First, Lemma~\ref{lem:wls_lln}(b), applied to the
half-sample, shows that the replicate differs by $o_p(n^{-1/2})$ from the
half-sample estimator with the limiting score. Second, that estimator is a
recomputation on the half-sample, so Lemma~4 of
\citet{yadlowsky2025evaluating} gives its conditional limit. Third,
the convergence of the conditional quantiles gives the coverage of the
percentile interval.

Let $P^*$ be the conditional law of the subsampling given the full evaluation
sample and its fitting randomization; the quantile $c^*_\beta$ of Corollary~\ref{cor:halfsample} is the
$\beta$-quantile of $Z_n^*$ under $P^*$, and $z_\beta$ is the $\beta$-quantile
of the standard normal distribution. In practice, a finite number of half-samples is drawn, and $c^*_\beta$ is
replaced by the empirical $\beta$-quantile of the replicates. Conditional weak convergence in probability is understood in the
bounded Lipschitz distance \citep[Section~23.2]{vandervaart1998}.

\begin{proof}[Proof of Corollary~\ref{cor:halfsample}]
\emph{Scores held fixed.} Let
$\widehat\theta_0^*=n_h^{-1}\sum_{i\in J}w_{n_h,J,i}\Gamma_{\mathrm{DIPW},i}^0$.
By \eqref{eq:delta_decomp},
$\sqrt{n_h}(\widehat\theta_{\mathrm{DIPW}}^*-\widehat\theta_0^*)
=-(\widehat\gamma-\gamma_0)'\Lambda_1^*-\widehat\gamma'\Lambda_2^*$, where
$\Lambda_1^*$ and $\Lambda_2^*$ are the sums $\Lambda_1$ and $\Lambda_2$ of the
proof of Theorem~\ref{thm:main} computed on $J$, with the weights
$w_{n_h,J,i}$ and $\sqrt{n_h}$ in place of $w_{n,i}$ and $\sqrt n$. The
observations in $J$ are an i.i.d.\ sample of size $n_h$ from $P$, and the
folds are those of the full sample, so Lemma~\ref{lem:wls_lln}(b) applies with
this $J$. For $\Lambda_1^*$, take $f=H_0$:
$n_h^{-1}\sum_{i\in J}w_{n_h,J,i}^2\|H_0(X_i)\|^2=\Op(1)$ by
\eqref{eq:generic_wlln} at sample size $n_h$, so $\Lambda_1^*=\Op(1)$. For
$\Lambda_2^*$, take $f=\Delta$ and bound
$n_h^{-1}\sum_{i\in J}w_{n_h,J,i}^2\|\Delta_i\|^2$ by H\"older's inequality as
in the proof of \eqref{eq:emp_nuisance}. Assumption~\ref{ass:weights}(a) holds
at sample size $n_h$, and
$n_h^{-1}\sum_{i\in J}\|\Delta_i\|^s\le(n/n_h)\,n^{-1}\sum_i\|\Delta_i\|^s=\op(1)$
by that proof; for $s=\infty$, the maximum over $J$ is at most the
full-sample maximum. Hence $\Lambda_2^*=\op(1)$.
Since $\widehat\gamma-\gamma_0=\op(1)$ by \eqref{eq:gamma_consistency}, and
hence $\widehat\gamma=\Op(1)$,
\begin{equation}\label{eq:halfsample_fixed}
\sqrt{n_h}(\widehat\theta_{\mathrm{DIPW}}^*-\widehat\theta_0^*)=\op(1).
\end{equation}

\emph{The reference estimator.} Let
$\widehat\theta_0=n^{-1}\sum_{i=1}^nw_{n,i}\Gamma^0_{\mathrm{DIPW},i}$ be the
full-sample reference estimator. Because $\Gamma^0_{\mathrm{DIPW},i}$ is a fixed
function of observation $i$, $\widehat\theta_0^*$ is $\widehat\theta_0$
recomputed on the i.i.d.\ sample indexed by $J$. Lemma~\ref{lem:oracle_rate} gives
$\sqrt n(\widehat\theta_0-\theta_w)=n^{-1/2}\sum_{i=1}^n\psi_{\mathrm{DIPW},i}+\op(1)$,
with $\E(\psi_{\mathrm{DIPW},i})=0$ and
$\E(\psi_{\mathrm{DIPW},i}^2)=V_{\mathrm{DIPW}}<\infty$. These are the
hypotheses of Lemma~4 of \citet{yadlowsky2025evaluating}, with
$n_h=\lfloor n/2\rfloor$ in place of $n/2$, so
\begin{equation}\label{eq:halfsample_oracle}
\sqrt n(\widehat\theta_0^*-\widehat\theta_0)\rightsquigarrow N(0,V_{\mathrm{DIPW}})
\quad\text{conditionally in probability.}
\end{equation}

\emph{Part (i).} By \eqref{eq:halfsample_fixed} and its full-sample
counterpart \eqref{eq:main_remainder},
\begin{equation}\label{eq:halfsample_linear}
Z_n^*=\sqrt n(\widehat\theta_{\mathrm{DIPW}}^*-\widehat\theta_{\mathrm{DIPW}})
=\sqrt n(\widehat\theta_0^*-\widehat\theta_0)+r_n^*,
\qquad r_n^*=\op(1),
\end{equation}
where the remainder is $\op(1)$ jointly over the data, the fitting
randomization, and the subsampling. For every $\epsilon>0$,
$\E\{P^*(|r_n^*|>\epsilon)\}=\Pp(|r_n^*|>\epsilon)\to0$, so
$P^*(|r_n^*|>\epsilon)\to_p0$ by Markov's inequality. The conditional Slutsky
lemma and \eqref{eq:halfsample_oracle} prove part (i).

\emph{Part (ii).} Because the limit distribution function in part (i) is
continuous and strictly increasing, Lemma~21.2 of \citet{vandervaart1998},
applied along subsequences on which the bounded Lipschitz distance tends to
zero almost surely, gives $c^*_\beta\to_p\sqrt{V_{\mathrm{DIPW}}}\,z_\beta$ for
every $\beta\in(0,1)$. The coverage of the percentile interval therefore
converges to $1-\alpha$ by \eqref{eq:main_clt}, Slutsky's theorem, and the
continuity and symmetry of the normal distribution.
\end{proof}

\end{document}